\documentclass[11pt,a4paper]{article}
\usepackage[margin=25mm]{geometry}
\usepackage{amsmath,amssymb}
\usepackage{tikz}
\usetikzlibrary{positioning,arrows.meta}
\usepackage{microtype}
\usepackage{graphicx}
\usepackage{float}
\title{Hybrid Numerical--Neural Simulation of Immiscible Two-Phase Flow in Porous Media}
\author{Sofianos Panagiotis Fotias\\[4pt]\small National Technical University of Athens, Athens, Greece}
\date{}
\begin{document}
\maketitle
\begin{abstract}
Repeated pressure calculations can account for a substantial part of the cost of simulating multiphase displacement in heterogeneous reservoirs. Holding the total flow field fixed over several transport timesteps reduces this cost but introduces errors as the saturation and phase mobilities evolve. We propose HDF, a hybrid numerical--neural method that corrects the resulting saturation and well-production predictions. The method learns a joint correction to cell and produced-water volumes and enforces water conservation and physical volume bounds. In two-dimensional incompressible oil--water displacement, HDF reduces the cumulative per-well water-production root-mean-square error of frozen flow by 82--93\% across eight reservoir models and two prediction interval regimes. It outperforms the tested direct and routing-based neural predictors, and appreciable improvements are obtained with data from only 16 reference simulations. Tests on unseen permeability fields demonstrate partial geological generalization without retraining. Conventional midpoint pressure updates remain more accurate, but controlled grid refinement reveals a computational crossover. On the $128\times128$ SPE10-derived grid, HDF reduces individual forecast time relative to midpoint by 17--28\% and the production error of frozen flow by approximately 71\%. For the shorter prediction interval, approximately 11,600 forecasts recover the initial computational cost when both methods satisfy a production-error target of 0.05\% of reservoir pore volume. These findings identify the benefits of conservative residual learning and the conditions under which it can become competitive with additional pressure calculations.
\end{abstract}

\section{Introduction}
\label{sec:introduction}
Reservoir simulation is used to predict the evolution of fluid distributions and well production under different development strategies. A reservoir forecast requires the spatial and temporal discretization of the governing partial differential equations and their numerical solution over successive timesteps. Although the cost of a single forecast may be acceptable, applications such as well-control optimization, history matching and uncertainty quantification require repeated evaluations of the reservoir model. Reducing the computational cost of these evaluations without compromising the accuracy of the quantities of engineering interest is therefore an important objective.

In waterflooding, water is injected into the reservoir to displace oil towards production wells. The pressure and saturation equations governing this immiscible two-phase flow are coupled through the phase mobilities. As displacement proceeds, changes in saturation modify the distribution of total flow throughout the reservoir. In sequential simulation, this coupling is resolved through successive pressure and transport calculations~\cite{aziz1979,lie2019}. The pressure calculation requires the solution of a globally coupled system, while explicit transport advances the saturation using local fluxes. These two calculations need not be performed at the same frequency. Adaptive and multiscale formulations have exploited the distinct numerical characteristics of pressure and transport to reduce the cost of reservoir simulation~\cite{tchelepi2007,jenny2005,hajibeygi2012}. In particular, a total flow field calculated at the beginning of an interval can be retained while saturation is advanced through several transport timesteps~\cite{lie2019,klemetsdal2020}. We refer to this approximation as frozen flow. This approach avoids repeated pressure calculations but neglects the redistribution of total flow caused by evolving mobilities. The resulting error affects both the displacement front and the production at individual wells.

Learned approximations offer an alternative route to reducing the computational cost of reservoir simulation. Neural surrogates can predict pressure and saturation for a range of reservoir properties and operating conditions. Neural operators, in particular, have been developed for oil--water displacement~\cite{zhang2022fno,alpak2023,badawi2025,santos2026} and geological carbon storage~\cite{wen2022,wen2023,jiang2024,diab2024}. Such models learn the reservoir response from simulation data rather than solving the governing equations at each forecast step.

An alternative is to retain the numerical procedure and use a learned model to accelerate or improve selected calculations. In reservoir simulation, learned models have been used to construct multiscale basis functions and accelerate nonlinear iterations~\cite{chan2020,silva2021}. Du et al.~\cite{du2023} combine learned pressure or interface-flux predictions with physical transport calculations, while Trifonov et al.~\cite{trifonov2025} and Lechevallier et al.~\cite{lechevallier2025} use learned estimates to initialize nonlinear solver iterations. Aslam et al.~\cite{aslam2026} reconstruct fine-scale reservoir responses from coarse-grid simulations using super-resolution learning. More generally, learned discretizations and corrections within numerical fluid solvers have been developed to improve inexpensive numerical solutions~\cite{barsinai2019,um2020,kochkov2021}, including flux corrections combined with physical admissibility constraints~\cite{timofeyev2025}. These hybrid approaches retain a numerical description of the physical system but use learning to address a particular source of computational cost or approximation error.

In this study, we investigate whether a network can correct the error introduced by frozen flow. The transport equation provides a physical motivation for this approach: differences in the divergence of the water flux and in the well phase rates accumulate into differences in water volumes over the prediction interval. Rather than reconstructing the omitted pressure updates, we seek to correct the accumulated effect of these errors. Since the reference and frozen-flow solutions conserve the same total water volume, their difference can be expressed as a zero-sum correction to cell and produced-water volumes. We therefore retain the initial pressure calculation and the conservative transport solution on the original reservoir grid, and train a network to correct the predicted water volumes over each interval while preserving conservation and physical volume bounds. This formulation combines a numerical description of the reservoir flow with a learned approximation of the unresolved pressure--transport coupling. It also allows the numerical solution to carry information about the permeability field and well controls into each prediction.

The value of this approach depends on more than its improvement over the uncorrected numerical solution. A network predicting the complete transition might exploit the same hydraulic information, while a conventional simulator could improve the frozen-flow solution simply by updating pressure more often. We therefore examine both alternatives. The first objective is to determine whether direct conservative correction improves forecast accuracy compared with direct neural prediction, learned transport allocation and other ways of combining numerical and neural predictions. The second objective is to establish the data requirements and investigate whether the correction transfers to new permeability fields. Finally, we examine the accuracy and computational cost of the method under controlled grid refinement and account for the initial cost of generating training data and fitting the network. This last comparison is essential for determining whether the method offers an advantage in repeated-forecast applications.

The study focuses on two-dimensional, incompressible oil--water displacement with rate-controlled wells. Section~\ref{sec:governing} introduces the governing equations and frozen-flow approximation, followed by the proposed methodology in Section~\ref{sec:hdf}. The experimental design and results are presented in Sections~\ref{sec:experiments} and \ref{sec:results}, respectively. Section~\ref{sec:discussion} discusses the applicability of the method, and Section~\ref{sec:conclusions} summarizes the findings.

\section{Governing equations and numerical formulation}
\label{sec:governing}

\subsection{Incompressible two-phase flow}
\label{sec:two_phase}
We consider immiscible oil--water displacement in a heterogeneous, two-dimensional porous medium. Both fluids and the rock formation are assumed incompressible, while gravity and capillary pressure effects are neglected. Under these assumptions, the flow dynamics can be described by a common pressure field, $p$, and the water saturation, $S_w$, with the oil saturation given by $S_o=1-S_w$.

The phase velocities follow Darcy's law~\cite{aziz1979,lie2019}:
\begin{equation}
    \mathbf{v}_{\alpha}=-\mathbf{K}\lambda_{\alpha}(S_w)\nabla p,
    \qquad \alpha\in\{w,o\},
    \label{eq:darcy}
\end{equation}
where $\mathbf{K}$ is the absolute permeability tensor and $\lambda_{\alpha}$ denotes the mobility of phase $\alpha$. Quadratic Corey-type relative permeability functions~\cite{corey1954} are employed throughout this study, yielding the phase mobilities
\begin{equation}
    \lambda_w(S_w)=\frac{S_w^2}{\mu_w},\qquad
    \lambda_o(S_w)=\frac{(1-S_w)^2}{\mu_o},
    \label{eq:phase_mobility}
\end{equation}
where $\mu_w$ and $\mu_o$ are the water and oil viscosities, respectively. The oil-to-water viscosity ratio in this study is approximately 3.08. The total mobility and water fractional-flow function are defined as
\begin{equation}
    \lambda_t=\lambda_w+\lambda_o,\qquad f_w=\frac{\lambda_w}{\lambda_t}.
    \label{eq:fractional_flow}
\end{equation}

Introducing the total Darcy velocity, $\mathbf{v}_t=\mathbf{v}_w+\mathbf{v}_o$, the governing equations become~\cite{buckley1942,lie2019}
\begin{equation}
    \nabla\cdot\left(-\mathbf{K}\lambda_t(S_w)\nabla p\right)=q_t,
    \label{eq:pressure_continuous}
\end{equation}
\begin{equation}
    \phi\frac{\partial S_w}{\partial t}+\nabla\cdot\left(f_w(S_w)\mathbf{v}_t\right)=q_w,
    \label{eq:transport_continuous}
\end{equation}
where $\phi$ is the porosity, and $q_t$ and $q_w$ represent the total-fluid and water volumetric source terms per unit bulk volume, respectively.

The reservoir is subject to impermeable external boundaries and operated through rate-controlled injection and production wells. Injection consists exclusively of water, whereas the produced phase fractions depend on the saturation at the corresponding well completions. Total injection and extraction rates are balanced at all times, consistently with the incompressible flow assumptions.

Equations~\eqref{eq:pressure_continuous} and \eqref{eq:transport_continuous} form a coupled pressure--transport system. For a prescribed saturation field and well-control configuration, the pressure equation determines the total flow field. The resulting velocities govern the evolution of saturation, which in turn modifies the phase mobilities and subsequently the pressure distribution. This coupling is central to the numerical approximation investigated in this work.

\subsection{Reference IMPES simulator}
\label{sec:reference}
The governing equations are solved using the implicit pressure--explicit saturation (IMPES) formulation~\cite{aziz1979,lie2019}, in which pressure is calculated from the current saturation and transport is advanced explicitly. The pressure calculation requires the solution of a globally coupled system, whereas the transport update uses local face fluxes. We use IMPES to investigate whether the frequency of these pressure calculations can be reduced. Fully implicit and sequential implicit methods provide alternative treatments of the pressure--transport coupling and can alleviate the timestep restrictions of explicit transport; comparisons with these formulations are outside the scope of this study. The governing equations are discretized on a Cartesian grid using a finite-volume formulation~\cite{aarnes2007,lie2012}. For a grid containing $N$ cells, the pore volume of cell $i$ is denoted by $C_i=\phi_i V_i$, where $V_i$ is the bulk cell volume. The corresponding water volume is
\begin{equation}
    m_i=C_i S_{w,i}.
    \label{eq:inventory}
\end{equation}
Expressing saturation in units of volume allows the water remaining in the reservoir and the water produced at the wells to be accounted for together.

The total volumetric flux across the face separating neighboring cells $i$ and $j$ is evaluated using a two-point flux approximation (TPFA)~\cite{lie2012}:
\begin{equation}
    Q_{ij}=T_{ij}\lambda_t(S_{w,d})(p_i-p_j),
    \label{eq:tpfa}
\end{equation}
where $T_{ij}$ is the geometric transmissibility, calculated using harmonic averaging of the permeability normal to the interface and the corresponding face geometry. The upstream cell $d$ is determined by the direction of the pressure gradient:
\begin{equation}
    d=\begin{cases}
        i, & p_i\geq p_j,\\
        j, & p_i<p_j.
    \end{cases}
    \label{eq:donor}
\end{equation}
The discrete pressure equation enforces total-fluid conservation in every grid cell:
\begin{equation}
    \sum_{j\in\mathcal N(i)}Q_{ij}=Q_i^{\mathrm{inj}}-Q_i^{\mathrm{prod}},
    \label{eq:discrete_pressure}
\end{equation}
where $\mathcal N(i)$ denotes the set of cells sharing a face with cell $i$, and $Q_i^{\mathrm{inj}}$ and $Q_i^{\mathrm{prod}}$ are the nonnegative injection and extraction rates assigned to that cell.

Since the upstream mobility in Eq.~\eqref{eq:tpfa} depends on the unknown pressure distribution, the pressure calculation is performed iteratively. For an assumed set of upstream directions, a sparse linear pressure system is assembled and solved. The resulting flux directions are then used to update the upstream mobilities, and the procedure is repeated until directional consistency is achieved within the prescribed numerical tolerance. A pressure gauge is imposed by fixing the pressure in one grid cell. Thus, a single pressure update may require multiple linear-system solutions.

Following the pressure calculation, the water flux is obtained through upstream fractional-flow weighting~\cite{aarnes2007,lie2019}:
\begin{equation}
    Q_{w,ij}=f_w(S_{w,d})Q_{ij}.
    \label{eq:water_flux}
\end{equation}
The water volumes in the cells are advanced using an explicit conservative transport update:
\begin{equation}
    m_i^{n+1}=m_i^n+\Delta t_n\left[
    -\sum_{j\in\mathcal N(i)}Q_{w,ij}^{n}
    +Q_i^{\mathrm{inj}}-Q_i^{\mathrm{prod}}f_w(S_{w,i}^{n})\right].
    \label{eq:reference_transport}
\end{equation}
The produced-water volume at producer $p$ during the same substep is
\begin{equation}
    \Delta b_p^n=\Delta t_n Q_p\sum_{i=1}^{N}\omega_{pi}f_w(S_{w,i}^{n}),
    \label{eq:production_substep}
\end{equation}
where $Q_p$ is the prescribed total extraction rate and $\omega_{pi}$ is the fraction of that rate assigned to cell $i$, satisfying
\begin{equation}
    \omega_{pi}\geq0,\qquad\sum_{i=1}^{N}\omega_{pi}=1.
    \label{eq:completion_weights}
\end{equation}
This formulation accommodates both single-cell well representations and spatially distributed completions.

The explicit transport timestep is restricted by a global Courant--Friedrichs--Lewy (CFL) stability condition~\cite{aarnes2007,lie2019}:
\begin{equation}
    \Delta t_n\leq\eta\min_{i:Q_{i,\mathrm{out}}^n>0}
    \left(\frac{C_i}{L_f Q_{i,\mathrm{out}}^n}\right),
    \label{eq:cfl}
\end{equation}
where $Q_{i,\mathrm{out}}^n$ denotes the total outward volumetric rate from cell $i$, including well extraction, and $L_f$ is an upper bound on the derivative of the fractional-flow function. The implementation uses
\begin{equation}
    L_f=\frac{(1+r_\mu)^2}{2r_\mu},\qquad
    r_\mu=\frac{\mu_o}{\mu_w}.
    \label{eq:lipschitz}
\end{equation}
A safety factor of $\eta=0.75$ is used for the reference simulations. Substeps are shortened as necessary to reach the prescribed times for changing well rates or recording the solution.

The reference simulator sequentially recalculates pressure and advances saturation at every transport substep. This procedure accounts for the evolving phase mobilities throughout displacement and provides the discrete numerical reference against which the approximate forecasting methods are evaluated.

The cost of the reference simulation therefore depends on both the number of transport substeps and the cost of recalculating pressure at each one.

\subsection{Frozen-flow numerical approximation}
\label{sec:frozen}
A straightforward approach to reducing the computational cost of sequential reservoir simulation is to decrease the frequency of pressure updates~\cite{lie2019,aarnes2007}.

Consider a prediction interval $[t,t+\tau]$, during which the prescribed well controls remain constant. Rather than recalculating the pressure distribution at every transport substep, the discrete pressure equation (Eq.~\eqref{eq:discrete_pressure}), with face fluxes defined by Eq.~\eqref{eq:tpfa}, is solved using the saturation field at the beginning of the interval. The resulting total face fluxes are denoted by
\begin{equation}
    \overline Q_{ij}=Q_{ij}\big(S_w(t),\mathbf u\big),
    \label{eq:frozen_flux}
\end{equation}
where $\mathbf u$ represents the prescribed well controls.

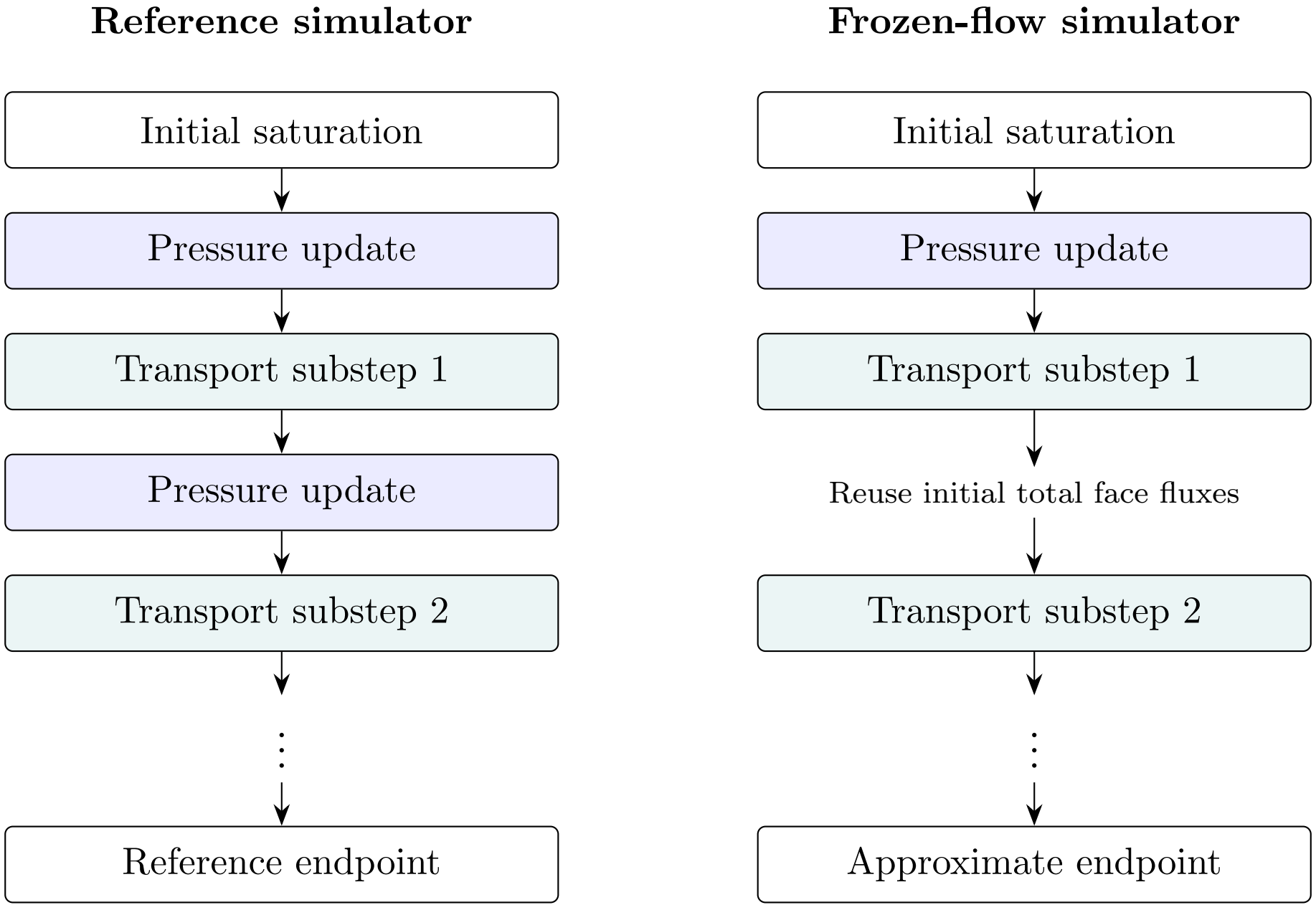
\begin{figure}[htbp]
\centering
\begin{tikzpicture}[
    block/.style={draw,rounded corners=2pt,minimum width=5.1cm,minimum height=7mm,align=center,font=\small},
    pressure/.style={block,fill=blue!8},
    transport/.style={block,fill=teal!8},
    arr/.style={-{Stealth[length=2mm]},thin},
    node distance=4mm
]
\node[font=\small\bfseries] (head1) {Reference simulator};
\node[block,below=of head1] (a0) {Initial saturation};
\node[pressure,below=of a0] (a1) {Pressure update};
\node[transport,below=of a1] (a2) {Transport substep 1};
\node[pressure,below=of a2] (a3) {Pressure update};
\node[transport,below=of a3] (a4) {Transport substep 2};
\node[below=of a4] (a5) {$\vdots$};
\node[block,below=of a5] (a6) {Reference endpoint};
\foreach \x/\y in {a0/a1,a1/a2,a2/a3,a3/a4,a4/a5,a5/a6} {\draw[arr] (\x) -- (\y);}
\node[font=\small\bfseries,right=3.0cm of head1] (head2) {Frozen-flow simulator};
\node[block] (b0) at (head2 |- a0) {Initial saturation};
\node[pressure] (b1) at (head2 |- a1) {Pressure update};
\node[transport] (b2) at (head2 |- a2) {Transport substep 1};
\node[font=\scriptsize,align=center] (b3) at (head2 |- a3) {Reuse initial total face fluxes};
\node[transport] (b4) at (head2 |- a4) {Transport substep 2};
\node (b5) at (head2 |- a5) {$\vdots$};
\node[block] (b6) at (head2 |- a6) {Approximate endpoint};
\foreach \x/\y in {b0/b1,b1/b2,b2/b3,b3/b4,b4/b5,b5/b6} {\draw[arr] (\x) -- (\y);}
\end{tikzpicture}
\caption{Schematic comparison of the sequential finite-volume reference simulator and the frozen-flow numerical approximation over a prediction interval. The latter retains the transport substeps while using a fixed total flow field evaluated at the beginning of the interval.}
\label{fig:frozen_workflow}
\end{figure}

These total fluxes are subsequently held fixed throughout the prediction interval. Although the sum of the water and oil fluxes at each face remains constant, the individual phase fluxes change as saturation evolves. The water flux is evaluated using the fractional-flow function in Eq.~\eqref{eq:fractional_flow}:
\begin{equation}
    \widetilde Q_{w,ij}^{n}=f_w(\widetilde S_{w,d}^{n})\overline Q_{ij}.
    \label{eq:frozen_water_flux}
\end{equation}
Here, the upstream cell is determined by the direction of the fixed total flux, and the tilde denotes quantities computed by the frozen-flow approximation. The approximate saturation trajectory is obtained using the same conservative finite-volume transport formulation as Eq.~\eqref{eq:reference_transport}:
\begin{equation}
    \widetilde m_i^{n+1}=\widetilde m_i^n+\Delta t_n\left[
    -\sum_{j\in\mathcal N(i)}\widetilde Q_{w,ij}^{n}
    +Q_i^{\mathrm{inj}}-Q_i^{\mathrm{prod}}f_w(\widetilde S_{w,i}^{n})\right].
    \label{eq:frozen_transport}
\end{equation}
During each transport substep, fractional flow and well phase-production rates are recalculated using the updated saturation field. The transport timestep remains subject to the CFL condition in Eq.~\eqref{eq:cfl}. Only the total face fluxes remain fixed throughout the prediction interval. Consequently, the frozen-flow approximation preserves the discrete phase-volume accounting of the underlying finite-volume scheme, subject to numerical precision. Figure~\ref{fig:frozen_workflow} illustrates the distinction between the two numerical procedures.

Its approximation error originates from changes in total mobility during the interval. As water displaces oil, the evolving mobility distribution alters the hydraulic conductance of the reservoir, potentially redistributing the total flow between alternative pathways. Holding the initial total fluxes fixed neglects this redistribution, leading to errors in both the saturation field and individual well responses.

The magnitude of these errors depends on the prediction interval, geological connectivity, fluid mobility contrast and operating conditions. Nevertheless, the frozen-flow approximation retains the principal physical structure of the original displacement problem at a reduced computational cost.

This observation motivates the proposed numerical--neural methodology. Instead of learning the complete reservoir transition directly, the objective is to retain the inexpensive numerical approximation and learn only the correction required to account for its unresolved pressure--transport coupling.

\section{Methodology}
\label{sec:hdf}
We propose a hybrid numerical--neural method, which we call HDF, to improve the frozen-flow approximation introduced in Section~\ref{sec:frozen}. Rather than learning the complete reservoir transition, HDF uses a neural network to correct the error of the numerical solution.

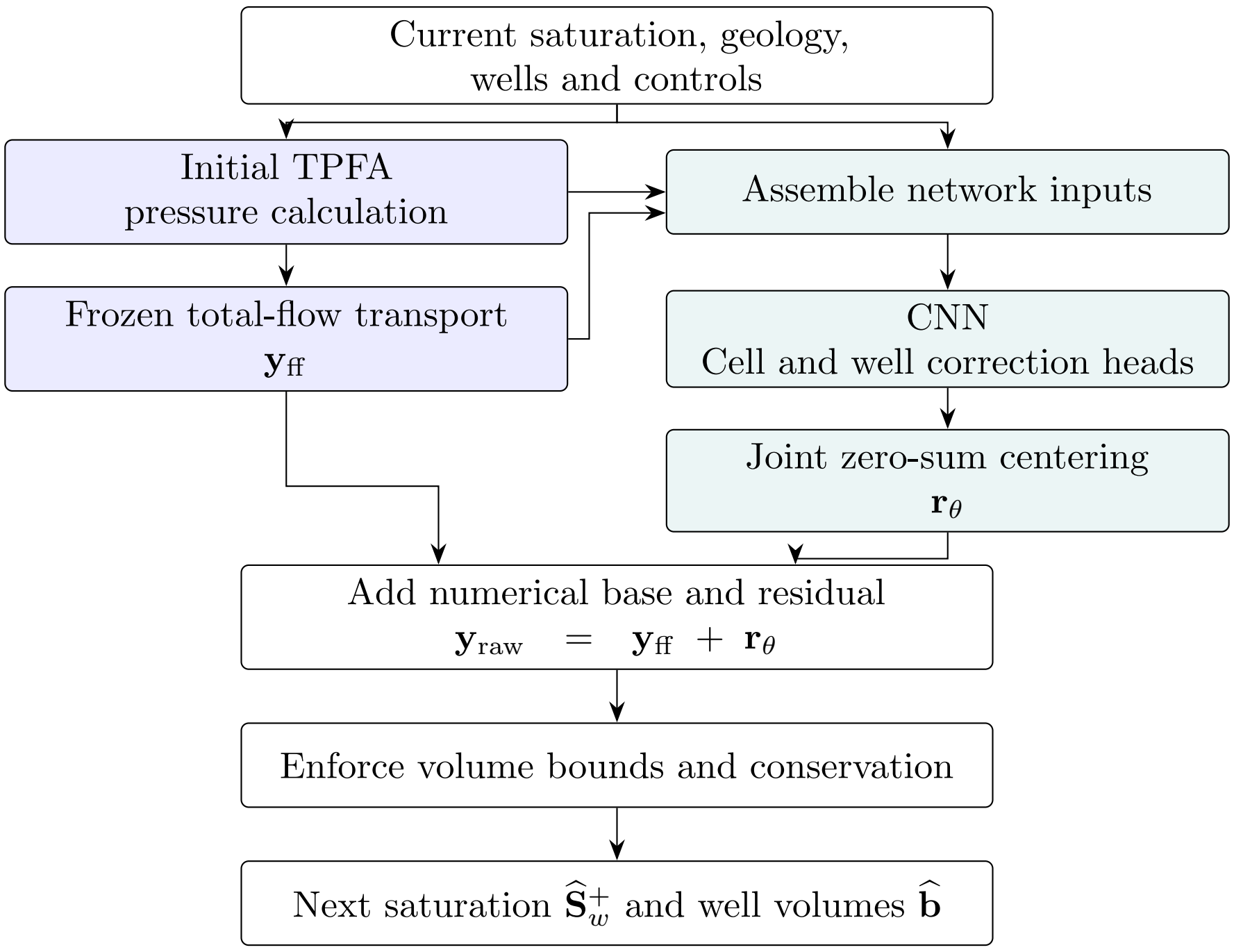
\begin{figure}[H]
\centering
\begin{tikzpicture}[
    base/.style={draw,rounded corners=2pt,align=center,font=\small,minimum height=8mm},
    phys/.style={base,fill=blue!8,text width=5.1cm},
    net/.style={base,fill=teal!8,text width=5.1cm},
    joint/.style={base,text width=6.9cm},
    arr/.style={-{Stealth[length=2mm]},thin},
    node distance=5mm
]
\node[joint] (input) at (0,0) {Current saturation, geology,\\wells and controls};
\node[phys] (press) at (-3.15,-1.30) {Initial TPFA\\pressure calculation};
\node[phys] (ff) at (-3.15,-2.70) {Frozen total-flow transport\\ $\mathbf y_{\mathrm{ff}}$};
\node[net] (features) at (3.15,-1.30) {Assemble network inputs};
\node[net] (cnn) at (3.15,-2.70) {CNN\\Cell and well correction heads};
\node[net] (center) at (3.15,-4.05) {Joint zero-sum centering\\$\mathbf r_\theta$};
\node[joint] (add) at (0,-5.35) {Add numerical base and residual\\$\mathbf y_{\mathrm{raw}}=\mathbf y_{\mathrm{ff}}+\mathbf r_\theta$};
\node[joint,below=of add] (repair) {Enforce volume bounds and conservation};
\node[joint,below=of repair] (out) {Next saturation $\widehat{\mathbf S}_w^+$ and well volumes $\widehat{\mathbf b}$};
\draw[arr] (input.south) -- ++(0,-.17) -| (press.north);
\draw[arr] (input.south) -- ++(0,-.17) -| (features.north);
\draw[arr] (press) -- (ff);
\draw[arr] (press.east) -- (features.west);
\draw[arr] (ff.east) -- ++(.20,0) |- ([yshift=-2mm]features.west);
\draw[arr] (features) -- (cnn);
\draw[arr] (cnn) -- (center);
\draw[arr] (ff.south) -- ++(0,-.90) -| ([xshift=-17mm]add.north);
\draw[arr] (center.south) -- ++(0,-.25) -| ([xshift=17mm]add.north);
\draw[arr] (add) -- (repair);
\draw[arr] (repair) -- (out);
\end{tikzpicture}
\caption{HDF transition over one constant-control interval. The initial pressure configuration supplies both the frozen-flow numerical transition and hydraulic inputs to the network. The cell and well heads produce a jointly balanced correction, followed by enforcement of the volume bounds and water balance.}
\label{fig:hdf_architecture}
\end{figure}

Figure~\ref{fig:hdf_architecture} illustrates the method. At the beginning of each prediction interval, we calculate the pressure and face fluxes using Eqs.~\eqref{eq:discrete_pressure} and \eqref{eq:tpfa}. We then advance saturation using Eq.~\eqref{eq:frozen_transport} and calculate the water produced at each well using Eq.~\eqref{eq:production_substep}. A convolutional neural network (CNN) receives this numerical solution together with the initial reservoir state, geology, well controls and flow information. Its two output heads predict corrections to the cell water volumes and well production. We combine these corrections to conserve the total water volume, add them to the numerical solution, and enforce the physical volume limits.

\subsection{Water-volume formulation}
\label{sec:joint_endpoint}
Consider a prediction interval $[t,t+\tau]$ with constant well controls. Equation~\eqref{eq:frozen_transport} gives the water volume in each cell after successive transport substeps, while summing the contributions in Eq.~\eqref{eq:production_substep} gives the water volume extracted at each producer over the interval. These quantities are linked by conservation: the sum of the water remaining in the reservoir and the water extracted at all producers must equal the initial water volume plus the injected water. Correcting saturation and production independently would not necessarily preserve this balance. We therefore correct both quantities together, in units of volume.

Let $N_p$ denote the number of producers and let $b_p$ be the water volume extracted at producer $p$ over the interval (the sum of its substep volumes $\Delta b_p^n$). We collect the cell and well water volumes in a single vector:
\begin{equation}
    \mathbf y=\begin{bmatrix}\mathbf m^+\\\mathbf b\end{bmatrix}
    \in\mathbb R^{N+N_p},
    \qquad \mathbf b=(b_1,\ldots,b_{N_p})^\top,
    \label{eq:joint_endpoint}
\end{equation}
where $\mathbf m^+=(m_1^+,\ldots,m_N^+)^\top$ contains the water volumes in the cells at the end of the interval, as defined in Eq.~\eqref{eq:inventory}.

The conservation condition fixes the total water volume available over the interval as the sum of the initial cell water volumes $m_i$ and the volume injected at the prescribed rates $Q_i^{\mathrm{inj}}$. The volume bounds follow from the fact that the water volume in each cell cannot exceed its pore volume $C_i$, and the water produced at well $p$ cannot exceed the total fluid volume extracted, $\tau Q_p$. We denote the total available water volume by $M$ and collect the upper volume limits in the vector $\mathbf c$:
\begin{equation}
    M=\sum_{i=1}^{N}m_i+\tau\sum_{i=1}^{N}Q_i^{\mathrm{inj}},
    \qquad
    \mathbf c=\begin{bmatrix}(C_i)_{i=1}^{N}\\(\tau Q_p)_{p=1}^{N_p}\end{bmatrix}.
    \label{eq:endpoint_budget}
\end{equation}
Since the cell and produced-water volumes must also be nonnegative, the predictions must belong to the following set:
\begin{equation}
    \mathcal Y(M,\mathbf c)=
    \{\mathbf y\in\mathbb R^{N+N_p}:\ \mathbf 0\leq\mathbf y\leq\mathbf c,\quad
    \mathbf 1^\top\mathbf y=M\}.
    \label{eq:feasible_endpoint}
\end{equation}
Here $\mathbf 1$ is a vector of ones, and the inequalities apply to each component. For an initial saturation between zero and one and balanced total well rates, $0\leq M\leq\mathbf 1^\top\mathbf c$, so the set is nonempty.

Let $\mathbf y_{\mathrm{ref}}$ and $\mathbf y_{\mathrm{ff}}$ denote the water-volume vectors in Eq.~\eqref{eq:joint_endpoint} obtained using the reference IMPES simulator (Section~\ref{sec:reference}) and the frozen-flow approximation (Section~\ref{sec:frozen}), respectively. Both calculations start from the same saturation field and use the same well controls. Since both conserve the total water volume $M$ in Eq.~\eqref{eq:endpoint_budget}, their difference satisfies
\begin{equation}
    \mathbf 1^\top(\mathbf y_{\mathrm{ref}}-\mathbf y_{\mathrm{ff}})=0.
    \label{eq:reference_residual_balance}
\end{equation}
Thus, in exact arithmetic, the signed volume errors across the cells and wells sum to zero. We use this property to constrain the correction predicted by the neural network.

\subsection{Learning the numerical residual}
\label{sec:residual}
Let $\mathbf r_\theta$ denote the volume correction predicted by the network, where $\theta$ represents its trainable parameters. As shown in Eq.~\eqref{eq:reference_residual_balance}, the difference between the reference and frozen-flow water volumes sums to zero. We impose the same condition on the predicted correction. The HDF prediction is therefore
\begin{equation}
    \widehat{\mathbf y}=
    \mathcal R_{M,\mathbf c}\big(\mathbf y_{\mathrm{ff}}+\mathbf r_\theta\big),
    \qquad \mathbf 1^\top\mathbf r_\theta=0,
    \label{eq:hdf_forward}
\end{equation}
where $\mathcal R_{M,\mathbf c}$ enforces the volume bounds and conservation condition in Eq.~\eqref{eq:feasible_endpoint}, as described in Section~\ref{sec:capacity}. The network learns the difference between the two numerical solutions rather than the complete reservoir transition. As the flow fields evolve differently, the CFL condition in Eq.~\eqref{eq:cfl} can also give different transport timesteps in the two solutions.

The two output heads predict quantities on different scales: a change in cell water volume depends on cell pore volume, whereas a change in well water production depends on the total fluid extracted over the prediction interval. We scale their outputs accordingly. Let $\tau_0$ denote a basic time interval at which well rates can change or simulation results are recorded. A prediction interval may span several such intervals, provided the well rates remain constant. Let $u_i$ be the unrestricted output of the cell head at cell $i$ and $z_p\in(0,1)$ the sigmoid output of the well head at producer $p$. Their preliminary volume corrections, $a_i$ and $d_p$, are given by
\begin{equation}
    a_i=\gamma C_i\frac{\tau}{\tau_0}u_i,
    \qquad d_p=\gamma\tau Q_p(2z_p-1),
    \qquad \gamma=0.10,
    \label{eq:residual_scaling}
\end{equation}
where $\gamma$ is a fixed scaling factor and the choice of $\tau_0$ is described in Section~\ref{sec:datasets}. The pore volume $C_i$ is defined in Eq.~\eqref{eq:inventory}, and $Q_p$ is the total extraction rate in Eq.~\eqref{eq:production_substep}. Both corrections account for the duration $\tau$ of the prediction interval. The sigmoid limits the preliminary well correction to $10\%$ of the total fluid volume extracted at that well. In contrast, the cell-head output $u_i$ is unrestricted, so the factor $\gamma$ scales but does not bound the cell correction.

If the network predicts additional water production, the corresponding volume must come from the water remaining in the reservoir. We therefore adjust the cell corrections so that their sum compensates for the well corrections. Since all cells have equal pore volumes within each reservoir, we distribute the imbalance uniformly across the cells, leaving the well corrections unchanged. The resulting components of $\mathbf r_\theta$ are
\begin{equation}
    r_i=a_i-\frac{1}{N}\left(\sum_{j=1}^{N}a_j+\sum_{p=1}^{N_p}d_p\right),
    \qquad r_{N+p}=d_p.
    \label{eq:residual_centering}
\end{equation}
where the first $N$ entries correct the cell volumes and the remaining $N_p$ entries correct well production. The corrections in Eq.~\eqref{eq:residual_centering} sum to zero, so adding them to the frozen-flow solution gives $\mathbf y_{\mathrm{raw}}=\mathbf y_{\mathrm{ff}}+\mathbf r_\theta$ with the same total water volume $M$.

\subsection{Conservation and volume bounds}
\label{sec:capacity}
Conserving total water volume is necessary but does not, by itself, prevent negative water volumes or saturations greater than one. Likewise, the predicted water production must not exceed the total volume extracted at each well. We therefore enforce the limits in Eq.~\eqref{eq:endpoint_budget} after adding the residual in Eq.~\eqref{eq:hdf_forward}.

First, we clip each component of $\mathbf y_{\mathrm{raw}}$ to the interval between zero and its upper volume limit. This ensures that the cell and well volumes are within their individual bounds, but may alter their sum. We calculate the difference $D$ between the required total water volume $M$ and the sum of the clipped volumes $\mathbf h$:
\begin{equation}
    \mathbf h=\min\{\max\{\mathbf y_{\mathrm{raw}},\mathbf 0\},\mathbf c\},
    \qquad D=M-\mathbf 1^\top\mathbf h.
    \label{eq:clip_budget}
\end{equation}
where the minimum and maximum are evaluated componentwise. A positive $D$ indicates that water must be added, whereas a negative $D$ indicates that water must be removed. To restore the balance without violating the volume limits, we distribute any missing water in proportion to the unused volume allowed in each cell and well, given by $\mathbf c-\mathbf h$. If there is excess water, we remove it in proportion to the existing volumes $\mathbf h$. If $D=0$, no further adjustment is required. This defines the correction map used in Eq.~\eqref{eq:hdf_forward}:
\begin{equation}
    \mathcal R_{M,\mathbf c}(\mathbf y_{\mathrm{raw}})=
    \begin{cases}
        \mathbf h+\dfrac{D}{\mathbf 1^\top(\mathbf c-\mathbf h)}(\mathbf c-\mathbf h), & D>0,\\[6pt]
        \mathbf h, & D=0,\\[2pt]
        \left(1+\dfrac{D}{\mathbf 1^\top\mathbf h}\right)\mathbf h, & D<0.
    \end{cases}
    \label{eq:capacity_repair}
\end{equation}
The available space is sufficient to add the missing water when $D>0$, since $D\leq\mathbf 1^\top(\mathbf c-\mathbf h)$. Likewise, when $D<0$, $-D\leq\mathbf 1^\top\mathbf h$. Equation~\eqref{eq:capacity_repair} thus restores conservation without violating the volume bounds and leaves an already valid prediction unchanged (implementation details in Appendix~\ref{app:volume_adjustment}).

The corrected saturation is $\widehat S_{w,i}^{+}=\widehat m_i^{+}/C_i$, following Eq.~\eqref{eq:inventory}. The oil volumes follow by subtraction: $C_i-\widehat m_i^+$ in each cell and $\tau Q_p-\widehat b_p$ at each producer. Under the incompressible, balanced-rate assumptions of Section~\ref{sec:two_phase}, conserving water volume also conserves oil volume. The correction enforces these global balances without reconstructing the individual face fluxes.

\subsection{Neural network architecture}
\label{sec:network}
\begin{figure}[H]
\centering
\begin{tikzpicture}[
    base/.style={draw,rounded corners=2pt,align=center,font=\small,inner sep=5pt,minimum height=8mm},
    arr/.style={-{Stealth[length=2mm]},thin}
]
\node[base,fill=blue!8,text width=2.2cm] (x) at (-5.6,0) {23 spatial\\input channels};
\node[base,fill=blue!8,text width=3.6cm] (enc) at (-2.0,0) {Shared encoder\\$3\times3$ convolution\\SiLU activation\\3 residual blocks\\34 channels $\mathbf F$};
\node[base,fill=teal!8,text width=5.1cm] (cell) at (3.1,1.10) {Cell head\\Linear $1\times1$ convolution\\Cell outputs $u_i$};
\node[base,fill=teal!8,text width=5.1cm] (well) at (3.1,-1.10) {Well head\\Four spatial pools per producer\\MLP: $136\to39\to1$\\SiLU, then sigmoid\\Well outputs $z_p$};
\draw[arr] (x) -- (enc);
\draw[arr] (enc.east) -- ++(.35,0) |- (cell.west);
\draw[arr] (enc.east) -- ++(.35,0) |- (well.west);
\end{tikzpicture}
\caption{Neural network used in HDF. A shared convolutional encoder supplies cellwise features to the cell head and pooled features to the well head. The resulting outputs are converted into volume corrections by Eq.~\eqref{eq:residual_scaling}.}
\label{fig:cnn_architecture}
\end{figure}
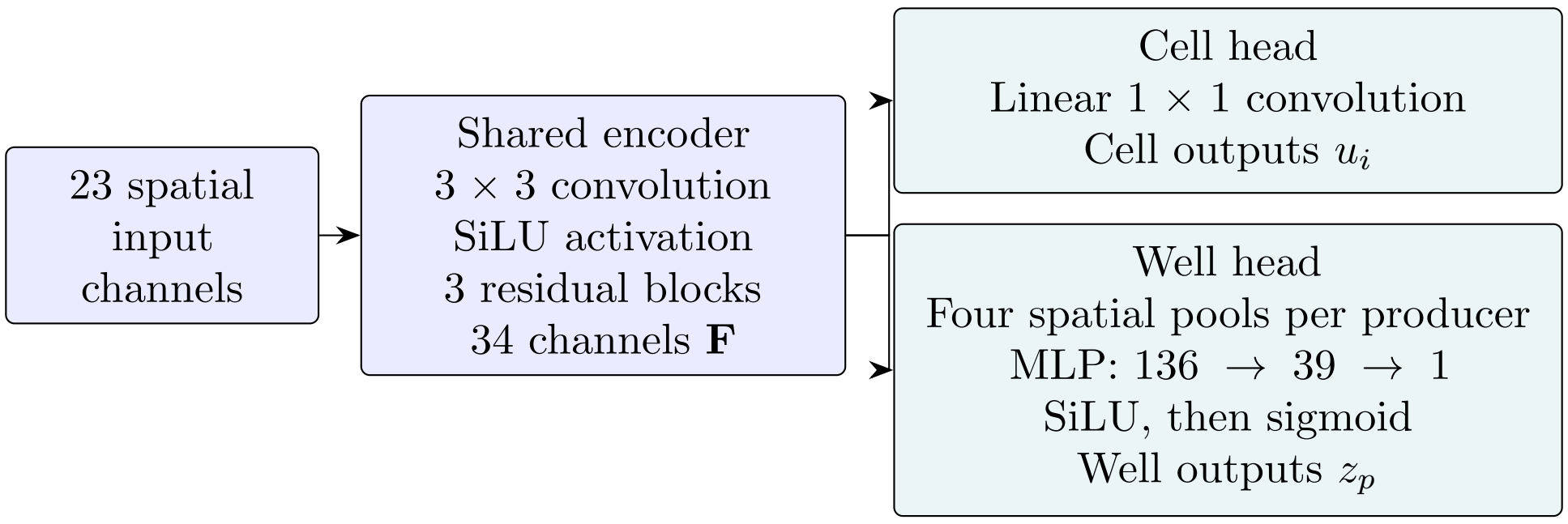

The CNN uses a shared encoder to extract spatial features and two output heads to convert these features into cell and well corrections. Figure~\ref{fig:cnn_architecture} shows how the two heads use the same feature field in different ways.

\paragraph{Input features.}
The network needs three types of information: the current reservoir conditions, the initial flow field and the numerical solution it must correct. The state, geology and controls describe the displacement problem; the hydraulic features describe how fluids are moving; and the frozen-flow solution supplies the approximate saturation and production predictions. Table~\ref{tab:hdf_features} lists the 23 input channels for the two-injector, two-producer configurations. Here $Q_*$ denotes the total injection rate. In addition to pressure and face fluxes, the hydraulic inputs describe the initial rate of change of water volume in each cell and the amount of fluid passing out of the cell relative to its pore volume. The frozen-flow features describe the final saturation and the fraction of water in the fluid produced at each well. All these quantities come from the calculations in Section~\ref{sec:frozen}. The input normalization is detailed in Appendix~\ref{app:network_inputs}.

\begin{table}[H]
\centering
\small
\renewcommand{\arraystretch}{1.10}
\caption{Spatial inputs to HDF. Scalar controls and duration are broadcast over the grid. Well locations are represented by single-cell masks or regional completion coverage maps, depending on the benchmark.}
\label{tab:hdf_features}
\begin{tabular}{@{}p{.21\linewidth}p{.62\linewidth}r@{}}
\hline
Group & Input fields & Channels\\
\hline
State and geology & Water saturation, water fractional flow, standardized log permeability, two normalized coordinates & 5\\
Well geometry & Two injector and two producer masks & 4\\
Controls & Four rates divided by $Q_*$, duration divided by $3\tau_0$ & 5\\
Initial hydraulics & Four signed total face fluxes, centered and scaled pressure, net water accumulation rate, outward flow relative to pore volume (log-scaled) & 7\\
Frozen-flow result & Frozen saturation and produced-water fractions at well locations & 2\\
\hline
Total & & 23\\
\hline
\end{tabular}
\end{table}

\paragraph{Spatial encoder and output heads.}
The encoder maps the 23 input channels to 34 feature channels using a $3\times3$ convolution and a SiLU activation~\cite{elfwing2018}. Three residual blocks with increasing dilation (1, 2 and 4) allow the network to extract information from progressively larger neighborhoods~\cite{he2016,yu2016}. Each block contains a dilated $3\times3$ convolution, a SiLU activation and a $1\times1$ convolution, followed by addition of the block input. A final SiLU activation yields the feature field $\mathbf F\in\mathbb R^{34\times N}$. The cell head uses a linear $1\times1$ convolution to produce one output $u_i$ from the feature vector $\mathbf F_{:,i}$ at each cell.

For well production, the network must account not only for the saturation at the completion but also for the surrounding flow field. The production head therefore summarizes $\mathbf F$ at four spatial scales for each producer: the completion, two Gaussian-weighted neighborhoods and the entire domain. Let $\pi_{p\ell i}$ denote the normalized weight of cell $i$ for region $\ell$ of producer $p$. Each weighted feature vector $\mathbf g_{p\ell}$ is calculated as
\begin{equation}
    \mathbf g_{p\ell}=\sum_{i=1}^N\pi_{p\ell i}\mathbf F_{:,i},
    \qquad \sum_i\pi_{p\ell i}=1,\qquad \ell=1,\ldots,4.
    \label{eq:production_pooling}
\end{equation}
The four 34-component vectors are concatenated to form a 136-component input to a multilayer perceptron (MLP). The MLP has one hidden layer of width 39 with a SiLU activation and one scalar output with a sigmoid activation, giving $z_p$ in Eq.~\eqref{eq:residual_scaling}. Its weights are shared across producers.

The pooling regions are defined in physical coordinates for the grid-refinement experiments, as described in Appendix~\ref{app:pooling}. HDF has 47,374 trainable parameters, independent of the number of grid cells.

\subsection{Training and autoregressive forecasting}
\label{sec:hdf_training}
We generate training data by running the reference IMPES simulator (Section~\ref{sec:reference}) over complete sequences of well controls. From each simulation we extract many shorter intervals of constant well rates, spanning one to three basic time intervals $\tau_0$. For each example, we calculate the frozen-flow solution from the reference saturation at the start of the interval and the prescribed rates. The saturation and produced-water volumes at the end of that interval in the reference simulation supply the training targets. Thus, a single reference simulation provides multiple examples of the error that HDF must learn to correct.

We minimize the errors in saturation and well production after enforcing the physical constraints. We also penalize the difference between the cell predictions before and after the volume adjustment in Eq.~\eqref{eq:capacity_repair}. Let $\mathbf S_w^{+}$ and $\mathbf b^{\mathrm{ref}}$ be the reference saturation and well-production targets, $\widehat{\mathbf S}_w^{+}$ and $\widehat{\mathbf b}$ the corresponding HDF predictions, and $y_{\mathrm{raw},i}$ the unbounded cell water volume before the adjustment. The loss function is
\begin{align}
    \mathcal L(\theta)={}&
    \frac{1}{N}\sum_{i=1}^N(\widehat S_{w,i}^{+}-S_{w,i}^{+})^2
    +\frac{0.30}{N_p}\sum_{p=1}^{N_p}
    \left(\frac{\widehat b_p-b_p^{\mathrm{ref}}}{\tau Q_*}\right)^2\notag\\
    &+\frac{0.10}{N}\sum_{i=1}^N
    \left(\widehat S_{w,i}^{+}-\frac{y_{\mathrm{raw},i}}{C_i}\right)^2.
    \label{eq:hdf_loss}
\end{align}
The first term is the mean squared error in final water saturation. The second is the mean squared error in individual well water production, normalized by the total injected volume $\tau Q_*$ to account for different interval durations and make it dimensionless. The third term penalizes changes to cell saturation caused by the volume adjustment in Eq.~\eqref{eq:capacity_repair}, encouraging the raw prediction to satisfy the physical constraints. The weights of the second and third terms are 0.30 and 0.10, respectively.

The network is trained using AdamW~\cite{loshchilov2019} with cosine learning-rate decay~\cite{loshchilov2017}. The optimization settings are given in Appendix~\ref{app:training_settings}, and the datasets and training budgets are described in Section~\ref{sec:experiments}.

During forecasting, the procedure in Fig.~\ref{fig:hdf_architecture} is repeated over successive prediction intervals. At each interval, we calculate a new pressure configuration from the current predicted saturation, advance the frozen-flow numerical solution, and apply the learned correction in Eq.~\eqref{eq:hdf_forward}. We use the corrected saturation as the starting state for the next interval and accumulate the predicted water volumes separately for each well. A prediction interval ends when the prescribed well rates change or the chosen maximum duration is reached at a forecast boundary. Thus, only the initial saturation and prescribed controls, together with the known geology and well geometry, are required to run an autonomous forecast; no reference solution is supplied after initialization. Each interval requires one pressure configuration (which may involve several linear solves), frozen-flow transport, one CNN evaluation and the volume adjustment. All of these operations are included in the reported forecast runtimes.

\section{Experimental methodology}
\label{sec:experiments}
\renewcommand{\topfraction}{.9}
\renewcommand{\textfraction}{.08}
\renewcommand{\floatpagefraction}{.75}

We first evaluate prediction accuracy by training and testing HDF separately on several reservoirs. We then examine how much reference simulation data is needed and whether the learned correction transfers to unseen permeability fields. Finally, we refine the grids of two fixed physical domains to determine when HDF offers a computational advantage over additional pressure calculations.

\subsection{Reservoir models}
\label{sec:benchmarks}
\begin{figure}[!htbp]
\centering
\includegraphics[width=\linewidth]{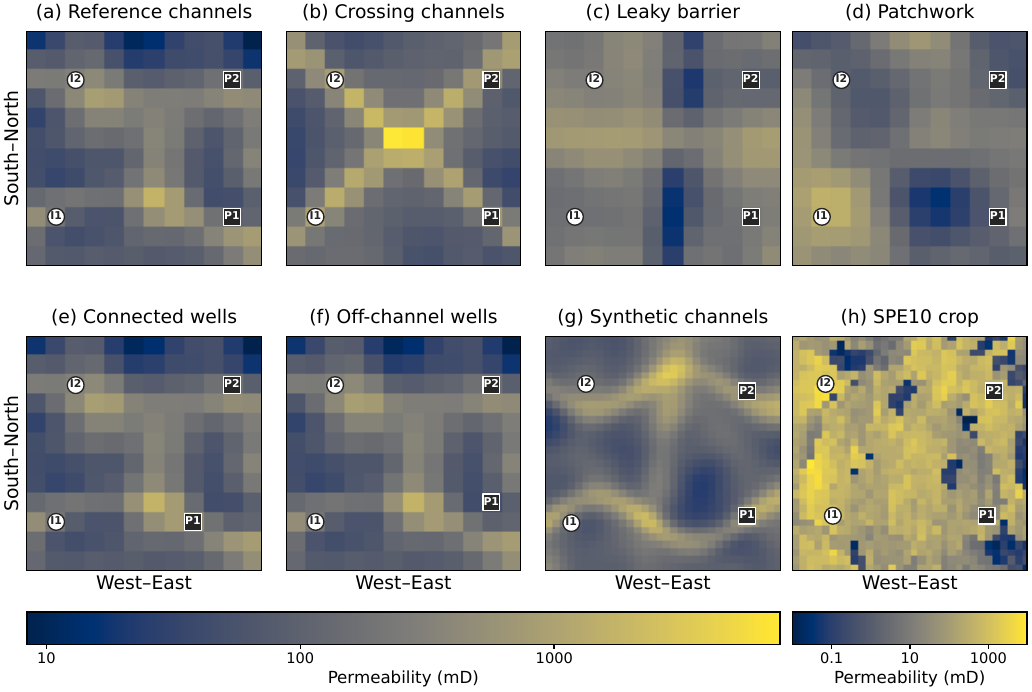}
\caption{Permeability distributions and well locations in the eight fixed-grid reservoir models. Circles indicate injectors (I) and squares indicate producers (P). For display, one model permeability unit corresponds to 100 mD in (a--g). Panel (h) uses the original SPE10 permeability values. Both color scales are logarithmic.}
\label{fig:small_geology}
\end{figure}

For the reservoir-specific accuracy study, we consider the eight models shown in Fig.~\ref{fig:small_geology}. Each contains two water injectors and two producers and has a uniform porosity of 0.2. The fluid properties are those introduced in Section~\ref{sec:two_phase}.

Four models use $12\times12$ grids with different permeability distributions: a reference channelized reservoir, a reservoir with crossing channels, a reservoir with a partially permeable barrier (leaky barrier), and a heterogeneous patchwork. These distributions provide different flow pathways on which to test the accuracy of the learned correction. We construct two additional $12\times12$ models using the first permeability distribution but changing the location of producer P1, placing it within or away from a high-permeability channel. The other three wells remain in the same locations. Finally, we consider two $32\times32$ models: a synthetic channelized reservoir and a region of SPE10 layer 85~\cite{christie2001spe10}. These provide a first comparison at a larger number of grid cells. The reservoir properties and construction are described in Appendix~\ref{app:reservoir_design}. These eight models are used to assess prediction accuracy after training on each reservoir.

\subsection{Well controls and datasets}
\label{sec:datasets}
To vary the direction and distribution of flow throughout the reservoir, we change which injector and which producer operate at the higher rate. At any given time, one injector supplies 82\% of the injected water and the other supplies the remaining 18\%. The same split is used for the total fluid extraction rates at the two producers. Total injection and extraction remain equal, as required by the incompressible formulation in Section~\ref{sec:two_phase}.

We measure forecast time by the fraction of reservoir pore volume (PV) injected, $t_D=Q_*t/\sum_i C_i$, where $Q_*$ is the constant total injection rate. To examine the effect of less frequent pressure updates, we use two maximum prediction durations: the basic interval $\tau_0$ (injection of $1/32$ PV) and $3\tau_0$ (injection of $3/32$ PV). Well rates can change after each basic interval. Rate changes insert additional prediction boundaries without shifting the regular forecast boundaries. Within either interval, the CFL condition determines the transport substeps. The simulation time scale is specified in Appendix~\ref{app:data_protocol}. The short interval is examined on all eight reservoirs, and the long interval on the channelized and patchwork $12\times12$ reservoirs and both $32\times32$ reservoirs.

We generate the datasets by running the reference IMPES simulator (Section~\ref{sec:reference}) with different initial saturation fields and sequences of well rates. Each simulation provides saturation fields and individual well-production volumes at successive times, from which we construct the training examples described in Section~\ref{sec:hdf_training}. For reservoirs examined at both prediction durations, we use the same reference simulations but extract different prediction windows and train separate networks for each regime. Separate simulations provide the validation dataset, used to select the best training checkpoint, and the test dataset, used to evaluate complete forecasts. The test sequences vary the order, timing and frequency of well-rate changes, so that we can assess predictions for new sequences of the same well-rate configurations rather than new rate magnitudes.

Table~\ref{tab:experiment_design} summarizes the datasets for each reservoir. We use fewer simulations to generate the datasets for the larger grids, where the reference calculations are more expensive. For a given reservoir, all learned methods use the same training data. We train each network three times with different random initializations to assess sensitivity to initialization, and compare the forecasts of all methods on the same test cases. Further details on dataset generation and network training are provided in Appendix~\ref{app:data_protocol}.

\begin{table}[!htbp]
\centering
\small
\caption{Number of reference simulations used to generate each dataset, per reservoir. Forecast duration is expressed as the total injected water volume divided by reservoir pore volume.}
\label{tab:experiment_design}
\begin{tabular}{@{}lrrrr@{}}
\hline
Reservoir models & Training & Validation & Test & Duration (PV)\\
\hline
Six $12\times12$ models & 208 & 12 & 16 & $3/4$\\
Channelized $32\times32$ & 64 & 8 & 12 & $9/16$\\
SPE10 $32\times32$ & 64 & 8 & 12 & $9/16$\\
\hline
\end{tabular}
\end{table}

\subsection{Comparison methods}
\label{sec:comparators}
We begin by comparing HDF with the frozen-flow approximation (Section~\ref{sec:frozen}) to determine how much the learned correction improves the numerical prediction. We then examine two alternatives: predicting saturation and production directly with a neural network, and improving the numerical solution by recalculating pressure more often.

\paragraph{Learned methods.}
To establish the value of the numerical base, we compare HDF with networks that predict the complete transition rather than its correction. A direct CNN predicts saturation and individual well production. FluxNet-D, a reservoir adaptation of FluxNet~\cite{lan2026fluxnet}, instead allocates water between cells and production wells using both the sending and receiving locations. The predicted transfers give the final cell and well volumes. We supply both types of network with initial hydraulic information to examine the value of knowing the flow field.

We also test two ways of using the frozen-flow solution within FluxNet-D: supplying the numerical result as an additional input, and forming a weighted average of the numerical and neural predictions with a weight learned by the network (the routing hybrid). Unlike the latter, HDF adds a direct volume correction to the numerical solution. Table~\ref{tab:main_comparators} summarizes the comparisons and their purpose. The networks have comparable sizes; implementation details are given in Appendix~\ref{app:comparison_details}.

\begin{table}[H]
\centering\small
\caption{Learned methods and the role of each comparison.}
\label{tab:main_comparators}
\begin{tabular}{@{}p{.30\linewidth}p{.64\linewidth}@{}}
\hline
Method & Purpose \\
\hline
Direct CNN & Predict the complete transition directly, with or without hydraulic inputs or additional production-sensitive training. \\
FluxNet-D & Predict the complete transition by allocating water between locations. \\
Hydraulic FluxNet-D & Assess the benefit of initial flow information. \\
Frozen-input FluxNet-D & Assess whether the frozen-flow solution is useful as an additional network input. \\
Routing hybrid & Combine the numerical and neural predictions using a learned mixing weight. \\
HDF & Correct the numerical solution directly while conserving water volume. \\
\hline
\end{tabular}
\end{table}

\paragraph{Numerical methods.}
A numerical alternative to learning the error of frozen flow is to update the flow field during the prediction interval. We consider the following methods, all using the transport scheme of Section~\ref{sec:reference}:
\begin{itemize}
\setlength{\itemsep}{1pt}
\item \textbf{Fixed pressure updates:} calculate pressure at the start of two, four or eight equally spaced subdivisions of the prediction interval.
\item \textbf{Midpoint:} use frozen flow to calculate the saturation field halfway through the interval, calculate pressure at that saturation, and advance the initial saturation over the entire interval using the resulting total fluxes.
\item \textbf{Adaptive pressure updates:} recalculate pressure when the change in total mobility exceeds a prescribed tolerance. We examine two tolerances to compare different levels of accuracy and computational cost.
\end{itemize}
The IMPES simulator described in Section~\ref{sec:reference}, which updates pressure at every transport substep, supplies the reference solution. Appendix~\ref{app:comparison_details} describes the pressure-update settings.

\paragraph{Forecast evaluation.}
\label{sec:metrics}
For each method, we evaluate complete forecasts in which each predicted saturation field initializes the next prediction interval. Our principal accuracy measure is the root-mean-square error (RMSE) of cumulative water production at individual wells:
\begin{equation}
 E_B=\left[\frac{1}{n_B}\sum_{r,p,k,s}(\widehat B_{rpks}-B_{rpk})^2\right]^{1/2},
 \label{eq:metric_prod}
\end{equation}
where $B_{rpk}$ is the reference cumulative water volume produced by well $p$ at observation time $k$ in simulation $r$, $\widehat B_{rpks}$ is the corresponding prediction for network initialization $s$, and $n_B$ is the number of observations. The sum includes the applicable initializations for the method being evaluated. All methods are compared at common observation times separated by $3/32$ PV injected.

We also evaluate saturation RMSE and interval water-production rate errors, check water and oil balances, and verify that predicted volumes satisfy the bounds in Eq.~\eqref{eq:feasible_endpoint}. Across different grid resolutions, production-volume errors are expressed as a percentage of total reservoir pore volume. We quantify the magnitude of the learned correction relative to the volume changes predicted by frozen flow. The definitions of this diagnostic and additional evaluation metrics are provided in Appendix~\ref{app:metric_details}.

Accurate well production depends on the accuracy of the predicted saturation fields. To examine this relationship independently of the learned well-production predictions, we use the reference simulator to recalculate production over each interval, starting from the saturation predicted by each method. We refer to this diagnostic as physical replay. The recalculated production is used only for evaluation; it does not alter the forecast.

In this first experiment, we train the learned methods separately for each reservoir and prediction interval regime considered in Section~\ref{sec:datasets}. We compare their complete forecasts with the numerical methods on the corresponding independent test simulations, using the production, saturation and physical-consistency measures defined above. This establishes how much accuracy is gained by correcting frozen flow, and how that gain compares with alternative ways of improving the forecast.

\subsection{Data requirements}
\label{sec:data_design}
The reference simulations needed to train HDF add to its computational cost. We therefore investigate how much the accuracy of HDF improves as more simulation data become available. Using the channelized and patchwork $12\times12$ reservoirs (Fig.~\ref{fig:small_geology}a,d), we construct training datasets from 16, 52, 104 and 208 reference simulations. We draw two sets of nested subsets from the full dataset and train HDF using the same number of optimization steps in every case, so that we vary the amount of available data rather than the training effort. We compare the resulting predictions with frozen flow, which requires no training, and with alternative neural networks trained on the full dataset. Appendix~\ref{app:data_protocol} gives the training settings.

\subsection{Geological generalization}
\label{sec:geology_design}
So far, each network is trained for a particular permeability distribution. We now investigate whether HDF can be trained on several reservoirs and then applied to new permeability fields without retraining. To this end, we generate 14 channelized permeability fields on $12\times12$ grids, varying the shape, position and permeability contrast of the channels while keeping the wells in the same locations. Six fields are used for training (14 simulations per field), two for validation (eight simulations per field), and six for testing (eight simulations per field). Of the six test fields, four are generated in the same way as the training fields and two have different channel orientations. This allows us to examine prediction accuracy both for new realizations of similar geology and for a different type of channel geometry. We compare HDF with the direct CNN and FluxNet-D supplied with hydraulic information, training a single network per method across the six training fields. Frozen flow, fixed pressure updates and midpoint provide numerical comparisons that require no training. As in the fixed-reservoir study, we repeat the training for three initializations. At evaluation, the permeability of the new reservoir is supplied to the trained network and the numerical solver. The permeability generation procedure and dataset details are given in Appendices~\ref{app:reservoir_design} and~\ref{app:data_protocol}.

\subsection{Computational scalability}
\label{sec:computational_protocol}
The motivation for HDF is to reduce the cost of repeated pressure calculations. To determine whether this reduction becomes more valuable as the number of cells increases, we discretize two reservoir domains at resolutions of $16\times16$, $32\times32$ and $64\times64$, and extend the SPE10-derived domain to $128\times128$. These domains are separate from the fixed-grid reservoirs of Section~\ref{sec:benchmarks}: one contains synthetic channels and the other covers a larger region of SPE10 layer 85. The corresponding permeability maps are shown in Fig.~\ref{fig:refinement_geology}. Within each domain, the physical dimensions, pore volume, well rates and completion regions remain fixed as the grid is refined. We can therefore examine the effect of grid resolution without increasing the physical size of the reservoir.

To limit the cost of generating training data, we train a separate HDF model at each resolution using 16 reference simulations. Eight further simulations provide the validation dataset and 12 provide the test dataset. All forecasts cover injection of $15/32$ PV, and the initial saturation fields and well-rate schedules are the same across the resolutions of each domain. Unlike the fixed-reservoir accuracy study, we train each network on windows of one to three basic intervals and use the same trained network for both prediction interval regimes. We compare HDF with the numerical methods of Section~\ref{sec:comparators} at both intervals. At $128\times128$, the comparison is restricted to the reference IMPES simulator, frozen flow, midpoint and an adaptive pressure-update method. No trained network is transferred between grid resolutions.

For each grid, we train HDF three times and select the network with the lowest validation loss before evaluating the test forecasts. We measure the time required for a complete forecast, including pressure calculations, transport, network evaluation and volume correction, as applicable. All methods use the same optimized pressure and transport implementations at each resolution. We consider both individual forecasts and batches of four independent forecasts to assess computational performance when several forecasts are required.

We evaluate computational efficiency by comparing forecast accuracy with runtime. In addition to identifying methods that offer favorable accuracy--runtime trade-offs, we determine which method is fastest for three illustrative production-error targets (0.01\%, 0.025\% and 0.05\% of reservoir pore volume). For HDF, this comparison uses the validation-selected network; results across all three initializations are also reported in Appendix~\ref{app:scaling_details}. The accuracy--runtime frontier and timing procedure are defined in Appendix~\ref{app:timing_details}.

Finally, the time saved by HDF in repeated forecasting must offset the cost of generating its training data and fitting the network. For a given production-error target, we estimate the number of forecasts at which the total cost of HDF becomes lower than that of the fastest numerical method meeting the same target (Appendix~\ref{app:amortization_details}).

\section{Results}
\label{sec:results}
We first examine how much the learned correction improves the frozen-flow prediction, then consider the data needed to learn it and its computational value relative to alternative pressure-update strategies.

\subsection{Forecasting accuracy}
\label{sec:forecast_accuracy}
The correction substantially improves the frozen-flow forecasts (Table~\ref{tab:forecast_errors}). For short prediction intervals, HDF reduces cumulative per-well production RMSE by 84--93\% across the six small reservoirs and by 84--87\% on the two larger reservoirs. For longer prediction intervals, the reduction ranges from 82 to 93\% across the four reservoirs tested. These results demonstrate the robustness of the correction across reservoir configurations after separate training on each.

HDF also achieves the lowest production RMSE among the learned methods tested, including the direct CNNs reported in Appendix~\ref{app:accuracy_details}. Bold in Table~\ref{tab:forecast_errors} identifies the best learned method where multiple methods are compared. All evaluated standalone FluxNet-D variants give larger errors than frozen flow at the short interval, whereas their relative accuracy varies at the longer interval. Providing the initial hydraulic information alone is therefore not sufficient to match the numerical approximation in the short-interval forecasts.

\begin{table}[H]
\centering
\caption{Production RMSE of learned methods and frozen flow.}
\label{tab:forecast_errors}
\vspace{4pt}
\footnotesize\setlength{\tabcolsep}{3.5pt}
\begin{tabular}{@{}lrr*{6}{r}@{}}
\hline
 & & & \multicolumn{6}{c}{RMSE ($1/144$ reservoir PV)} \\
Reservoir & Grid & Interval & \multicolumn{3}{c}{FluxNet-D} & \shortstack{Routing\\hybrid} & HDF & \shortstack{Frozen\\flow} \\
\cline{4-6}
 & & & Original & Hydraulic & Frozen input & & & \\
\hline
Reference channels & 12 & Short & 0.1778 & 0.1934 & 0.1490 & 0.0186 & \textbf{0.0111} & 0.1489 \\
Crossing channels & 12 & Short & 0.1942 & 0.1607 & 0.1512 & 0.0227 & \textbf{0.0149} & 0.1358 \\
Leaky barrier & 12 & Short & 0.2057 & 0.1775 & 0.1476 & 0.0148 & \textbf{0.0120} & 0.1092 \\
Patchwork & 12 & Short & 0.2522 & 0.1946 & 0.1984 & 0.0170 & \textbf{0.0127} & 0.0812 \\
Connected wells & 12 & Short & 0.1892 & 0.2010 & 0.1544 & 0.0180 & \textbf{0.0135} & 0.1397 \\
Off-channel wells & 12 & Short & 0.1715 & 0.1706 & 0.1456 & 0.0212 & \textbf{0.0135} & 0.1451 \\
Synthetic channels & 32 & Short & -- & 0.3028 & 0.2484 & 0.0526 & \textbf{0.0223} & 0.1749 \\
SPE10 crop & 32 & Short & -- & 0.4793 & 0.4456 & 0.0436 & \textbf{0.0241} & 0.1518 \\
Reference channels & 12 & Long & 0.2201 & 0.2304 & 0.2162 & 0.0446 & \textbf{0.0298} & 0.4204 \\
Patchwork & 12 & Long & 0.2399 & 0.1987 & 0.2201 & 0.0282 & \textbf{0.0207} & 0.2175 \\
Synthetic channels & 32 & Long & -- & -- & -- & -- & 0.0540 & 0.4480 \\
SPE10 crop & 32 & Long & -- & 0.8328 & 0.8279 & 0.1361 & \textbf{0.0605} & 0.3342 \\

\end{tabular}
\end{table}

\label{sec:ablation_results}
The comparison also shows that the way we use the numerical solution matters. Providing the frozen-flow prediction as an input to FluxNet-D gives substantially larger errors than using it as the starting point for the prediction (the routing hybrid and HDF), despite comparable network sizes and input information. The direct correction in HDF further improves on the routing hybrid, reducing its short-interval production error by 19--40\% across the six small reservoirs. The paired comparisons and uncertainty intervals are given in Appendix~\ref{app:accuracy_details}.

The comparison with numerical methods addresses a different question: can HDF improve the forecast more efficiently than additional pressure calculations? Table~\ref{tab:numerical_forecast_errors} reports the production errors for the four reservoirs and both interval regimes used for this comparison. HDF is more accurate than two fixed pressure updates in all eight cases and than four updates in seven. However, midpoint and the tighter adaptive method both achieve lower errors than HDF in all eight cases. Neither is uniformly the most accurate numerical method; the best result also depends on the reservoir and interval duration.

\begin{table}[H]
\centering
\caption{Production RMSE of HDF and numerical methods. Bold denotes the lowest error.}
\label{tab:numerical_forecast_errors}
\vspace{4pt}
\footnotesize\setlength{\tabcolsep}{3.5pt}
\begin{tabular}{@{}ll*{8}{r}@{}}
\hline
& & \multicolumn{8}{c}{RMSE ($1/144$ reservoir PV)} \\
Reservoir & Interval & HDF & \multicolumn{4}{c}{Fixed pressure updates} & Midpoint & \multicolumn{2}{c}{Adaptive} \\
\cline{4-7}\cline{9-10}
 & & & 1 & 2 & 4 & 8 & & Standard & Tight \\
\hline
Reference channels & Short & 0.0111 & 0.1489 & 0.0645 & 0.0244 & \textbf{0.0077} & 0.0092 & 0.0483 & 0.0104 \\
 & Long & 0.0298 & 0.4204 & 0.2086 & 0.0953 & 0.0392 & 0.0214 & 0.0553 & \textbf{0.0110} \\
Patchwork & Short & 0.0127 & 0.0812 & 0.0373 & 0.0117 & \textbf{0.0058} & 0.0062 & 0.0343 & 0.0072 \\
 & Long & 0.0207 & 0.2175 & 0.1072 & 0.0506 & 0.0215 & 0.0100 & 0.0377 & \textbf{0.0077} \\
Synthetic channels & Short & 0.0223 & 0.1749 & 0.0849 & 0.0403 & 0.0189 & \textbf{0.0051} & 0.0461 & 0.0117 \\
 & Long & 0.0540 & 0.4480 & 0.2247 & 0.1110 & 0.0536 & 0.0246 & 0.0488 & \textbf{0.0119} \\
SPE10 crop & Short & 0.0241 & 0.1518 & 0.0779 & 0.0386 & 0.0182 & \textbf{0.0057} & 0.0418 & 0.0098 \\
 & Long & 0.0605 & 0.3342 & 0.1866 & 0.0992 & 0.0508 & 0.0152 & 0.0468 & \textbf{0.0100} \\

\end{tabular}
\end{table}

\begin{figure}[H]
\centering
\includegraphics[width=\linewidth]{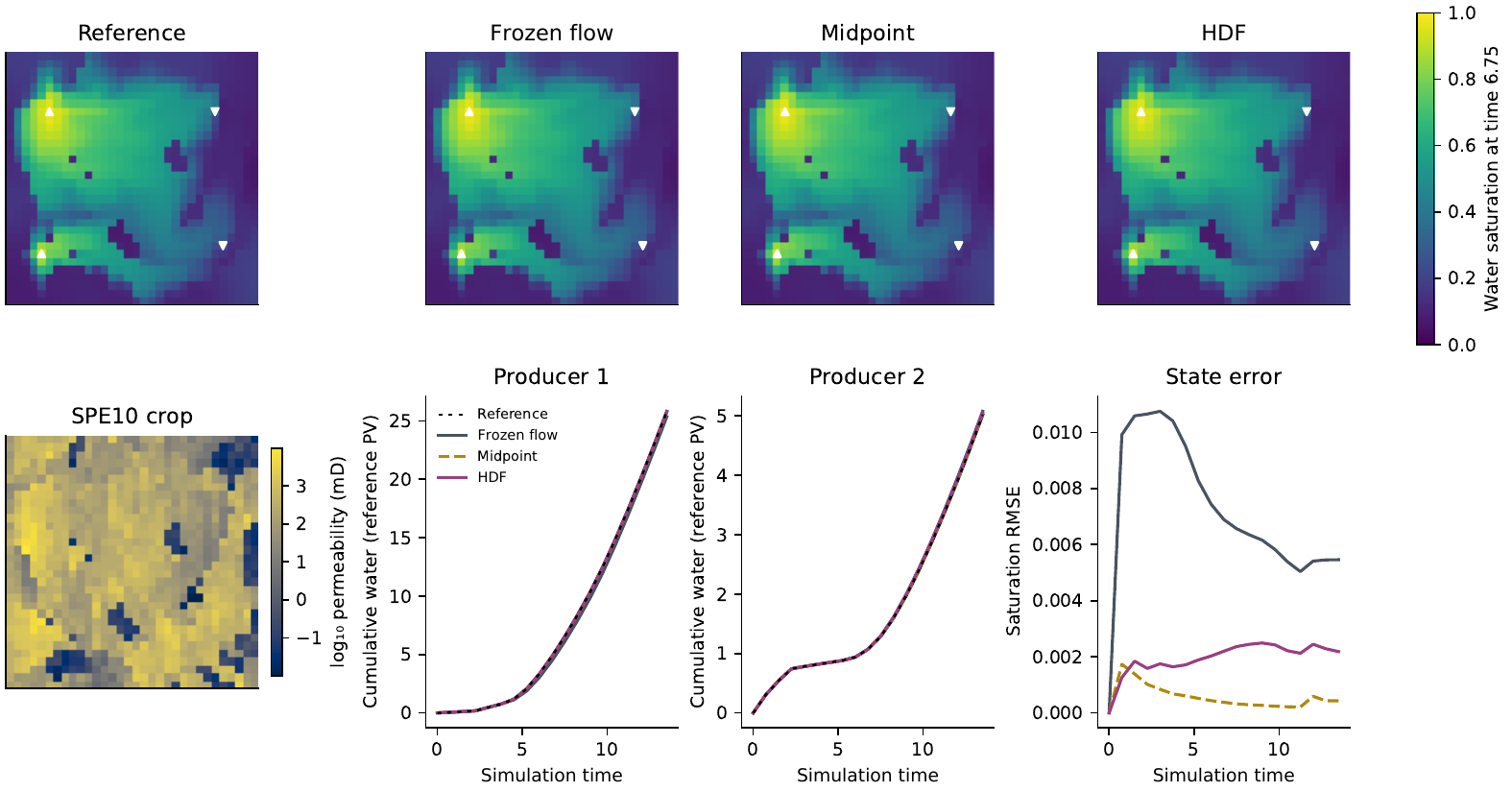}
\caption{Short-interval SPE10 forecast under an unseen control sequence. Top: saturation at $9/32$ PV injected. Bottom: permeability, well production and saturation error. Dashed black curves denote reference production.}
\label{fig:spe10_forecast}
\end{figure}

Figure~\ref{fig:spe10_forecast} illustrates a forecast on the SPE10-derived reservoir under a new control sequence. HDF follows the reference production curves closely and reduces the saturation error of frozen flow. Midpoint remains closer to the reference. The practical comparison must therefore account for both accuracy and computational cost, as examined in Section~\ref{sec:scaling_results}.

\subsection{Saturation accuracy and volume conservation}
\label{sec:physical_results}
The production improvement is accompanied by more accurate saturation predictions. Across the six small reservoirs, HDF gives global saturation RMSE below 0.001, compared with approximately 0.004--0.005 for frozen flow and 0.012--0.013 for hydraulic FluxNet-D. On the larger SPE10 crop, HDF reduces saturation RMSE from 0.0085 to 0.0027 and water-rate RMSE from 0.0299 to 0.0064 relative to frozen flow.

When the reference simulator is used to calculate production from the predicted states (Section~\ref{sec:metrics}), HDF also improves the forecasts. On the SPE10 crop, the replay production error decreases from 0.1267 for frozen flow to 0.0229 for HDF. The correction thus improves the saturation fields that determine subsequent well responses, rather than only the predicted well volumes.

The mean relative correction magnitude (Appendix~\ref{app:metric_details}) is only 1.33\%. Water and oil balances and volume bounds are maintained to numerical precision, with negligible additional volume adjustment. Appendix~\ref{app:physical_details} reports the corresponding residuals, volume bounds and replay results, including the larger refinement grids.

\subsection{Data requirements}
\label{sec:data_results}
\begin{figure}[!htbp]
\centering
\includegraphics[width=\linewidth]{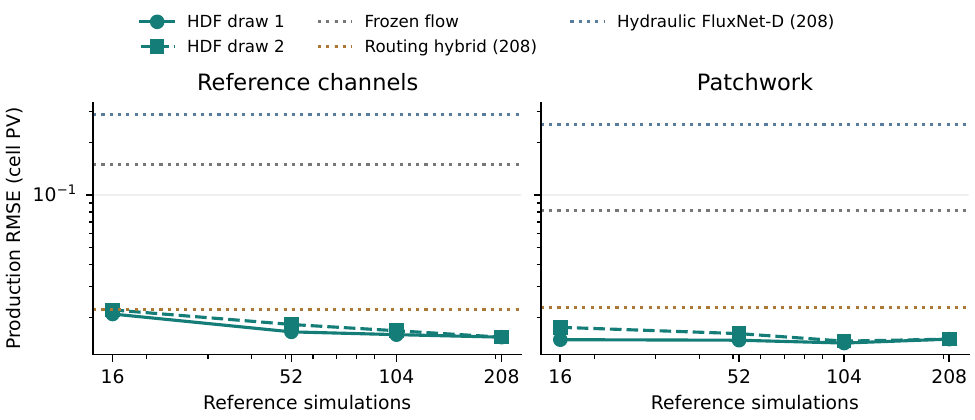}
\caption{Cumulative production RMSE versus number of reference simulations on the reference channelized and patchwork reservoirs, with fixed optimizer-update budgets. Two nested draws of the smaller subsets share the same full-data HDF fits. Horizontal lines denote frozen flow (no training), full-data routing hybrid and full-data hydraulic FluxNet-D. Results are pooled over three seeds; the two curves show subset sensitivity rather than confidence intervals.}
\label{fig:learning_curves}
\end{figure}

Learning only the correction allows HDF to benefit from a relatively small training dataset. With 16 reference simulations, it removes at least 78\% of the frozen-flow production error in both reservoirs and both training-subset draws (Fig.~\ref{fig:learning_curves}). It also outperforms the tested standalone hydraulic networks trained on 208 trajectories. Increasing the number of reference simulations yields smaller additional gains, with the amount of data needed to approach full-data accuracy varying between the two reservoirs.

\subsection{Geological generalization}
\label{sec:transfer_results}
We next examine whether the correction can be applied to new permeability fields without retraining. A model trained on six geological realizations reduces the frozen-flow production RMSE by 73\% on four unseen realizations from the same family and by 51\% on two rotated-channel realizations. HDF also improves on the two standalone hydraulically informed neural predictors on every test map. The numerical base uses the permeability of the new reservoir directly, allowing the network to focus on correcting the resulting forecast. Midpoint and the eight-update solver nevertheless remain more accurate. Appendix~\ref{app:data_results} provides the complete learning-curve and geological transfer comparisons.

\subsection{Accuracy and computational cost}
\label{sec:scaling_results}
The benefit of a one-pressure correction depends on the cost of the numerical alternatives. On the $12\times12$ reservoirs, midpoint is both faster and more accurate than HDF. On the fixed $32\times32$ reservoirs, HDF takes 22--31\% less time than midpoint, at the expense of higher prediction error. Since these fixed-reservoir tests use different geological models and well configurations, they do not isolate the effect of grid size. We therefore turn to the controlled refinement study of Section~\ref{sec:computational_protocol}, using the same optimized pressure and transport implementations for all methods.

Up to $64\times64$, HDF trained on data from 16 simulations reduces the production RMSE of frozen flow by 50--84\% and saturation RMSE by 24--55\%. On the $128\times128$ SPE10-derived grid, the production error decreases by approximately 71\% at both prediction intervals, while the saturation error decreases by 17--21\%. Midpoint remains more accurate at every resolution, but the cost of the neural correction becomes smaller relative to that of additional pressure and transport calculations.

\begin{figure}[H]
\centering
\includegraphics[width=\linewidth]{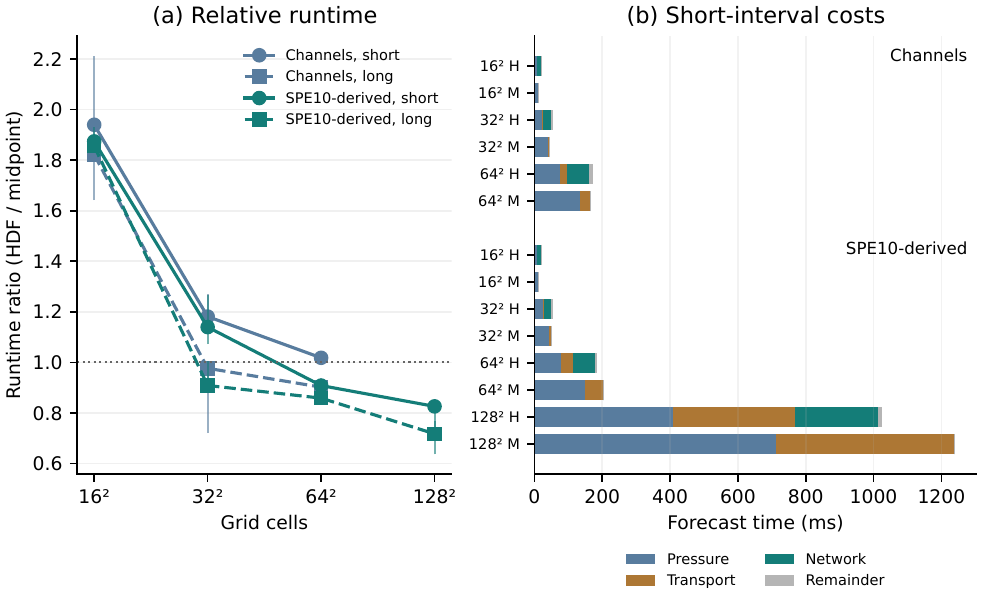}
\caption{Computational scaling. (a) HDF-to-midpoint runtime ratio with ranges across three timing repeats; the dotted line denotes equal runtime. (b) Median short-interval forecast costs for HDF (H) and midpoint (M), excluding training. See Appendix~\ref{app:scaling_details} for timing aggregation.}
\label{fig:refinement_scaling}
\end{figure}

Figure~\ref{fig:refinement_scaling}(a) shows that the HDF-to-midpoint runtime ratio for the SPE10-derived domain decreases from approximately 1.87 to 0.83 for the shorter interval and from 1.86 to 0.72 for the longer interval between $16\times16$ and $128\times128$. At the largest resolution, the median reduction across paired timing repeats is 17.4\% and 28.2\%, respectively. The cost breakdown in Fig.~\ref{fig:refinement_scaling}(b) illustrates why. For the shorter interval, pressure and transport calculations saved by HDF relative to midpoint amount to about 0.47~s at $128\times128$, compared with about 0.25~s spent evaluating the network. Thus, the computational advantage grows despite the increasing cost of neural evaluation.

\begin{figure}[H]
\centering
\includegraphics[width=.94\linewidth]{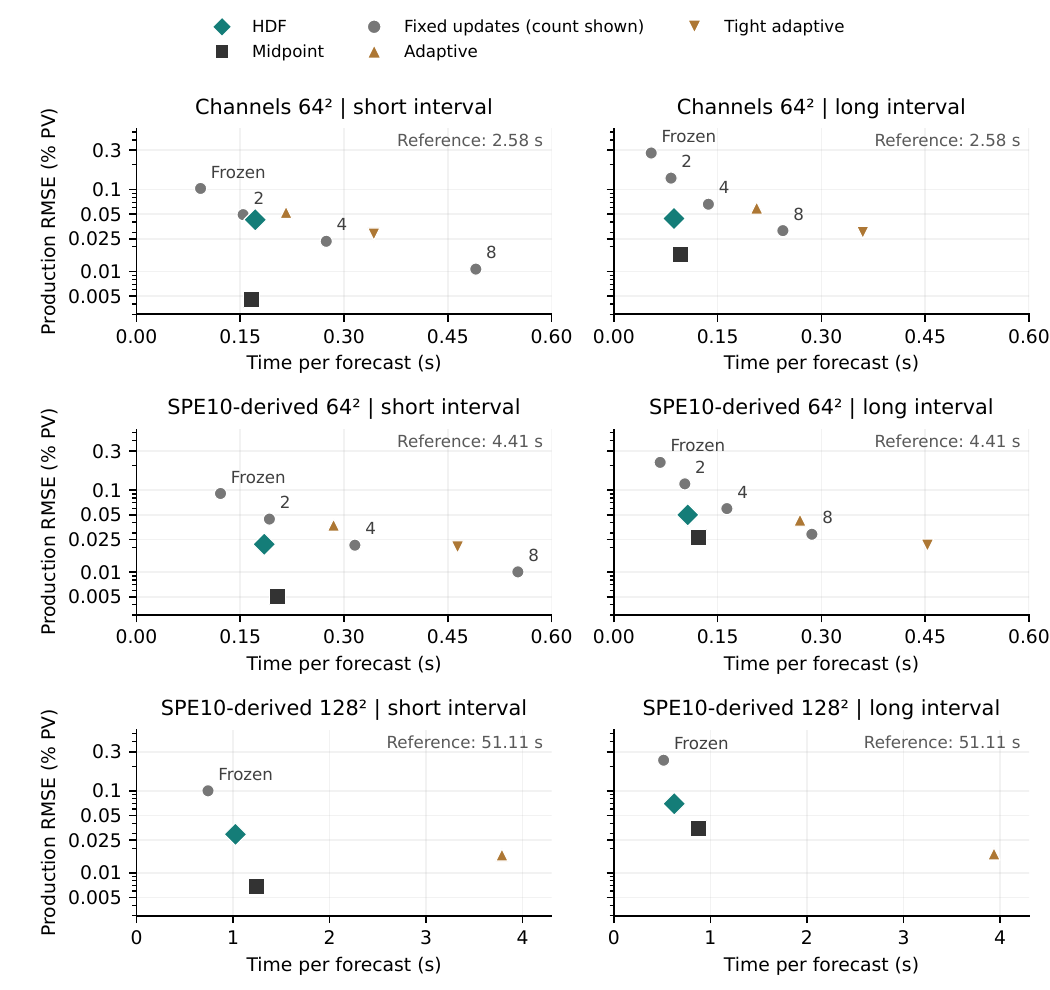}
\caption{Production accuracy and runtime for individual forecasts. The $128\times128$ comparison uses fewer numerical alternatives; its adaptive mobility threshold is 0.10. Reference IMPES (zero error) runtime is indicated in each panel.}
\label{fig:refinement_pareto}
\end{figure}

Figure~\ref{fig:refinement_pareto} compares production accuracy and runtime on the finest grid of each domain and retains the $64\times64$ SPE10-derived results for comparison. The preferred region is toward the lower left, where forecasts are both faster and more accurate. At $64\times64$, HDF is nondominated in three of the four individual-forecast cases and in all four batched cases. The exception for individual forecasts is the short-interval channelized reservoir, where midpoint is both faster and more accurate. At $128\times128$, HDF is nondominated among the tested methods at both intervals: frozen flow is faster but less accurate, while midpoint is slower but more accurate. When four independent forecasts are evaluated together, HDF reduces time per forecast relative to midpoint by 17.5\% and 23.7\% for the shorter and longer intervals, respectively.

The practical value of these savings depends on the required accuracy. On the short-interval $64\times64$ SPE10-derived grid, HDF achieves a production RMSE of 0.0219\% of reservoir pore volume in 185~ms. At $128\times128$, its error is 0.0295\% and its median runtime is 1.02~s, compared with 0.0069\% and 1.24~s for midpoint. HDF is the fastest tested method at the 0.05\% production-error target on this grid. At the longer interval, however, its error increases to 0.0696\%, exceeding all three prescribed targets. Therefore, larger runtime savings do not necessarily imply a wider range of acceptable accuracy requirements. The full refinement results, solver timings and sensitivity to training initialization and reference discretization are given in Appendix~\ref{app:scaling_details}.

\subsection{Cost of repeated forecasting}
\label{sec:amortization_results}
For repeated forecasts on the same reservoir, the initial cost of generating reference data, preparing the network inputs and fitting the network can be recovered through savings on subsequent forecasts. For a given production-error target, we divide this initial cost by the time saved per forecast relative to the fastest tested numerical method meeting that target. This gives the number of forecasts needed to break even, provided HDF also meets the target and is faster.

At $64\times64$, favorable comparisons require approximately 20,200--50,900 forecasts to recover the initial cost. At $128\times128$, the shorter-interval SPE10-derived case meets the 0.05\% production-error target and breaks even with midpoint after approximately 11,600 forecasts, despite the larger preparation cost. For 100,000 forecasts, the estimated total CPU cost is 29.16 hours with HDF and 34.45 hours with midpoint, including the initial cost for HDF. This corresponds to a saving of 5.29 hours (15.4\%). The longer interval yields greater recurring savings, but only at a more permissive accuracy requirement than the prescribed targets.

The larger-grid results therefore identify a more favorable computational regime for repeated forecasting. These estimates depend on reusing the trained network and on the required accuracy; they compare the numerical alternatives actually tested at each resolution (Appendix~\ref{app:amortization_details}).

\section{Discussion}
\label{sec:discussion}
HDF occupies an intermediate position between a conventional numerical simulator and a neural surrogate. The numerical solution accounts for the reservoir properties and operating conditions, while the learned component corrects the error associated with less frequent pressure updates. The observed geological generalization relies on computing a numerical solution for each new permeability field. Nevertheless, unlike a conventional simulator, HDF requires training data representative of the conditions under which it is applied.

The joint water-volume formulation ensures global conservation and physical volume bounds, but does not establish local consistency of the corrected transition with a particular set of face fluxes. The physical replay results indicate that HDF improves the reservoir states responsible for subsequent well responses. For engineering applications, however, computational efficiency must be evaluated against the accuracy required in saturation, cumulative production and production rates. A production-only error target may not be sufficient for all applications.

The results identify repeated forecasting on a fixed reservoir or within a geological family as a potential application of HDF. Its computational advantage depends on the cost of the pressure solver and the reuse of the trained network. The study is limited to explicit sequential simulation of two-dimensional incompressible displacement with rate-controlled wells. Transfer between grid resolutions, generalization to new well configurations and fluid properties, and performance on three-dimensional reservoirs remain untested. The growing runtime advantage observed up to $128\times128$ on the SPE10-derived domain is accompanied by increasing HDF prediction errors. Comparisons on additional large reservoir domains and with fully implicit and sequential implicit solvers are needed to assess its wider computational applicability.

\section{Conclusions}
\label{sec:conclusions}
This study investigated conservative neural correction of the numerical error introduced by retaining a fixed total flow field during transport. HDF reduces cumulative per-well production RMSE by 82--93\% relative to frozen flow across the tested reservoir models, while preserving global water conservation and physical volume bounds. Direct correction of the numerical prediction proves more effective than the tested alternatives that use it as an input or combine it with a learned transport prediction. Saturation and physical replay errors also decrease.

Substantial improvements are obtained using only 16 reference simulations, and training on multiple permeability fields enables the correction to improve forecasts on unseen realizations. Conventional midpoint pressure updates remain more accurate and are faster on the small reservoirs. On the $128\times128$ SPE10-derived grid, HDF reduces individual forecast time relative to midpoint by 17--28\%. At the shorter interval and a production-error target of 0.05\% of reservoir pore volume, the initial computational cost is recovered after approximately 11,600 forecasts; the longer interval provides greater runtime savings but exceeds the prescribed error targets. These results demonstrate the accuracy benefits of conservative residual learning and identify a potential computational advantage for repeated reservoir forecasting, subject to the required accuracy and the extent of model reuse.

\clearpage
\appendix
\section{Network implementation details}
\label{app:implementation}
\subsection{Input normalization}
\label{app:network_inputs}
The total injection rate $Q_*$ is constant across the prescribed control patterns. The following transformations are used for the input channels in Table~\ref{tab:hdf_features}. We normalize the four signed total face fluxes of each cell by $Q_*$; fluxes on external boundaries are zero. The initial pressure field is centered by its spatial mean $\overline p$ and transformed as $\operatorname{asinh}[(p_i-\overline p)/p_*]$, where the pressure scale is $p_*=Q_*\mu_w/\operatorname{median}(T_{ij})$ and $T_{ij}$ is the face transmissibility in Eq.~\eqref{eq:tpfa}. To describe the initial change in cell water volume, we include the net water accumulation rate (the bracketed term in Eq.~\eqref{eq:reference_transport}), divided by $Q_*$. We also include $\log(1+\tau Q_{i,\mathrm{out}}/C_i)$, which measures how much total fluid passes out of a cell during the interval relative to its pore volume, using the initial outward flow rate defined in Eq.~\eqref{eq:cfl}. Finally, the frozen-flow solution provides the predicted saturation field and the average produced-water fraction $b_{p,\mathrm{ff}}/(\tau Q_p)$ at each well, represented in a spatial map at the corresponding completion region.

\subsection{Spatial pooling and well representation}
\label{app:pooling}
For single-cell wells, the two Gaussian pooling widths are two and five grid cells. For the controlled grid-refinement experiments, the first pool instead uses the distributed completion rate weights from Eq.~\eqref{eq:production_substep}, and the Gaussian widths are fixed at $2/32$ and $5/32$ of the shorter physical domain dimension. The input well masks represent the fraction of each cell covered by the corresponding completion region. Where the refinement benchmarks use directional permeability, the geological input is the standardized mean of the two log-permeability components. These adjustments account for the changing grid representation while retaining the same network structure. Models at different grid resolutions are trained separately.

\subsection{Training settings}
\label{app:training_settings}
The initial hydraulic features and the frozen-flow solution can be calculated before training and stored for repeated use. Intermediate and final reference saturation fields and well-production targets are not used as network inputs. Training requires neither fluid-origin labels nor future pressure fields or reference sensitivities.

We average the loss over each minibatch and optimize the network using AdamW, with an initial learning rate of $2\times10^{-3}$, weight decay of $10^{-4}$, cosine learning-rate decay to $1.5\times10^{-4}$, and gradient norm clipping at 2. We select the checkpoint that minimizes the sum of the first two loss terms on the development trajectories. Sample counts, training budgets and data splits are given in Section~\ref{sec:experiments}.

\subsection{Numerical volume adjustment}
\label{app:volume_adjustment}
In the numerical implementation, we use denominator floors and limit the redistribution fractions to at most one for numerical robustness. We assess conservation and volume bounds to finite-precision tolerances in the experiments. The adjustment is defined by Eq.~\eqref{eq:capacity_repair}.

\section{Experimental design and computational settings}
\label{app:experimental_details}
\setcounter{figure}{0}
\setcounter{table}{0}
\renewcommand{\thefigure}{\thesection.\arabic{figure}}
\renewcommand{\thetable}{\thesection.\arabic{table}}
\subsection{Reservoir construction}
\label{app:reservoir_design}
The three alternative small-grid permeability fields have the same mean and standard deviation of log permeability as the reference channelized field, but different spatial connectivity. The moved-well configurations change only the location of producer 1.

The two $32\times32$ fixed-reservoir benchmarks use single-cell well completions. The SPE10 crop uses both horizontal permeability components from rows 104--135 and columns 14--45 of the source layer (zero-based indexing). Its native horizontal permeability spans approximately $0.010$--$9{,}706$ mD. The aspect ratio of the source cells is retained in the transmissibilities, but porosity is set uniformly and all cells are active. This is a benchmark-derived permeability model, not a reconstruction of the original SPE10 simulation problem. The cell pore volumes of these two reservoirs are scaled to preserve a total pore volume of 144 reference-cell pore volumes, as in the small-grid cases.

For geological transfer, a separate family of synthetic channelized $12\times12$ fields is generated using smooth random backgrounds and two high-permeability bands with variable position, curvature, width and contrast. The training, development and held-out permeability realizations are disjoint. Two further held-out fields have rotated channel orientations and a different anisotropy of the random background. Well locations are fixed in this experiment, allowing permeability transfer to be examined independently of well-location transfer.

\begin{figure}[!htbp]
\centering
\textbf{(a) Synthetic channels}\\[1mm]
\includegraphics[width=.98\linewidth]{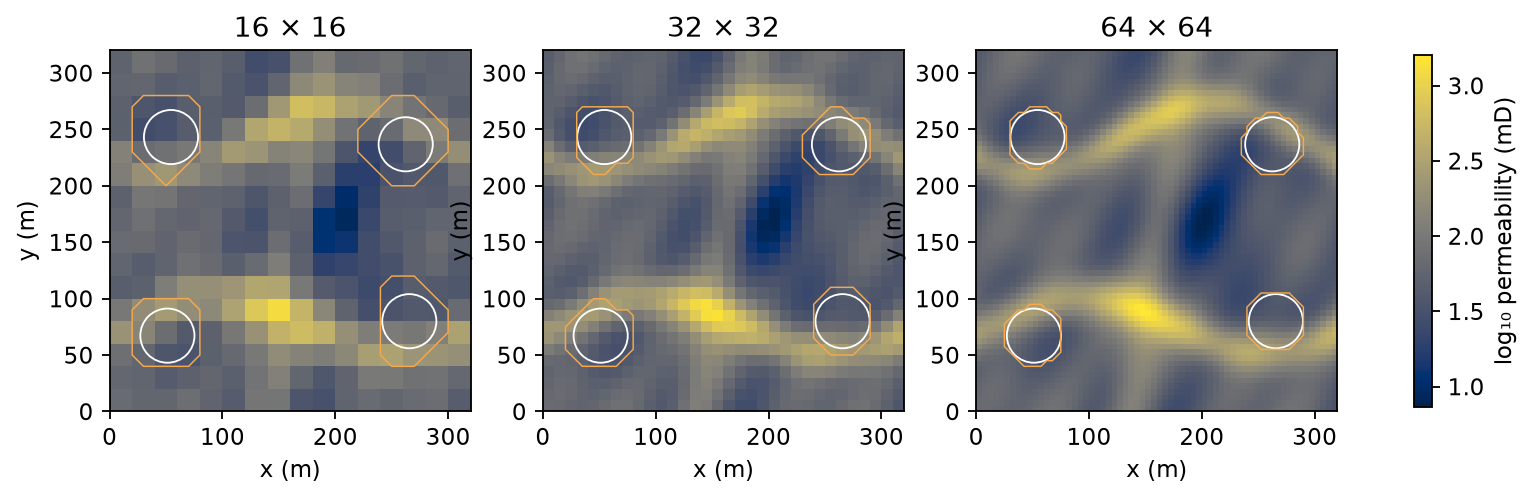}\\[2mm]
\textbf{(b) SPE10-derived region}\\[1mm]
\includegraphics[width=.98\linewidth]{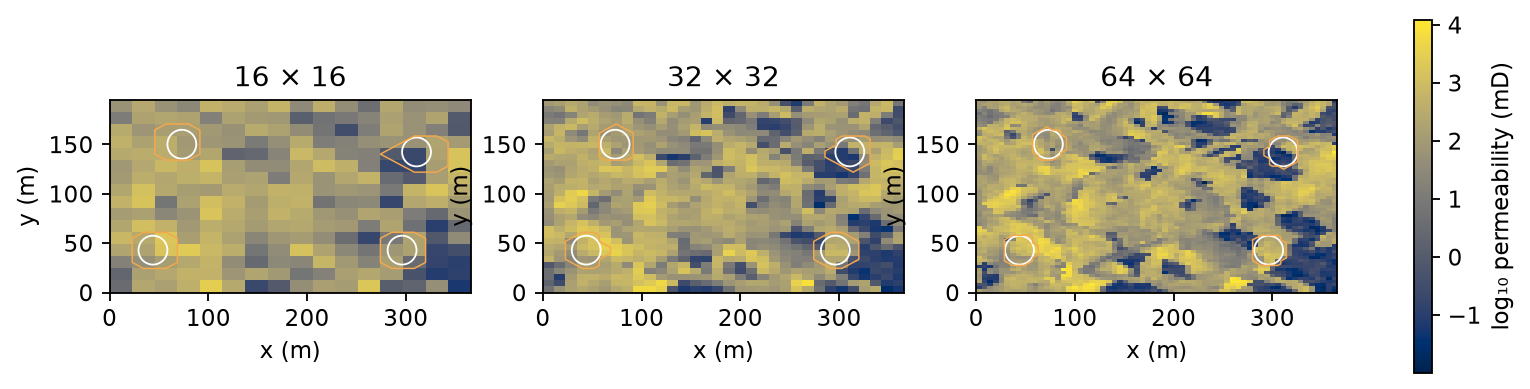}
\caption{Permeability fields and distributed well completions in the controlled spatial refinement benchmarks. Each row represents a fixed physical domain at the three common computational resolutions. White circles mark the prescribed physical completion regions; orange contours delineate their cellwise representation. The color scales show log-base-ten permeability in mD.}
\label{fig:refinement_geology}
\end{figure}

\paragraph{Controlled spatial refinement.}
In Fig.~\ref{fig:refinement_geology}, the first refinement family is a synthetic channelized domain of dimensions $320\times320\times1$ m, with permeability sampled from a common $512\times512$ virtual raster. The second uses a larger region of SPE10 layer 85, covering 64 native rows and all 60 columns, starting at row 88. Its physical dimensions are $365.76\times195.072\times0.6096$ m. At each resolution, synthetic permeability is aggregated using geometric cell averages, and SPE10 directional permeability is resampled using exact overlap-weighted geometric averages of the native log-permeability fields. The geometric transmissibility uses the resulting face-normal permeability and the physical face area-to-distance ratio. Permeability is divided by a fixed scale within each family for the pressure calculation; the relative spatial contrasts and directional ratios are retained.

The refinement benchmarks use circular completion regions with fixed physical centers and radius equal to $7.5\%$ of the shorter domain dimension. The fraction of each cell covered by the completion is estimated on the common virtual raster and normalized to distribute each prescribed well rate among its completion cells. Initial saturation fields are likewise sampled on the virtual raster and averaged to each resolution. The total pore volume and well rates are unchanged across grids. This construction reduces artificial increases in near-well turnover caused by shrinking a point completion under refinement. It does not impose identical discrete hydraulic connectivity across resolutions; spatial discretization and permeability averaging still affect the flow solution. The largest resolutions evaluated are $64\times64$ for the synthetic domain and $128\times128$ for the SPE10-derived domain. Refinement beyond the native SPE10 cell count changes the numerical representation of the same permeability field; it does not introduce new geological information.

\subsection{Control schedules, datasets and training budgets}
\label{app:data_protocol}
The viscosity values used in the simulator are $\mu_w=0.65$ and $\mu_o=2.0$ on a common viscosity scale. The basic control interval is $\tau_0=0.75$, and the maximum prediction duration is $\tau_0$ or $3\tau_0$. A prediction interval ends at a control change or the next prescribed forecast boundary. The scaled domain pore volume is 144 reference-cell pore volumes; the total injection and extraction rates are each 6 reference-cell pore volumes per unit time. The individual high and low well rates are 4.92 and 1.08 on this scale. The small-grid, larger single-cell and refinement trajectories span 24, 18 and 15 basic control intervals, respectively, corresponding to injection of 75\%, 56.25\% and 46.875\% of the domain pore volume.

Training trajectories contain constant or forward-ordered combinations of the four controls. Independent evaluations include four schedule families: forward ordering with aligned switching times, reverse ordering, switching at previously unused switching times, and more frequent switching. The individual rate configurations are familiar to the networks; the experiment tests new sequences of those controls, not extrapolation to new rate magnitudes. Initial saturation fields are spatially varying, generated independently of the control sequences. Within each refinement family, the same control and initial-field designs are used at each resolution to permit paired comparison across grids.

The fixed-reservoir datasets used for the accuracy comparison in Table~\ref{tab:forecast_errors} are summarized in Table~\ref{tab:experiment_design}. The neural networks use matched training data and three random initializations (177, 298 and 419). The small-grid fits use 32 epochs (2,496 optimizer updates), and the larger single-cell fits use 18 epochs (1,296 updates). Architecture selection uses separate development data from the channelized and patchwork reservoirs, with the geometric mean of production RMSE relative to FluxNet-D as the selection criterion and a 2\% margin favoring simpler architectures. The selection fits use 16 epochs and one initialization. Additional development evaluation sets contain 24 simulations per $12\times12$ reservoir and 16 for the synthetic $32\times32$ reservoir; these are disjoint from the tests in Table~\ref{tab:experiment_design}. The final test cases are generated independently of the training, model-selection and validation datasets.

Data efficiency is evaluated on the reference and patchwork fields using nested subsets of 16, 52, 104 and 208 whole training trajectories. Two independently drawn nested subsets are considered per field, sharing the full-data fit. Each fit receives 1,248 optimizer updates, so smaller subsets are revisited more often. This isolates the reference trajectory requirement from differences in optimizer effort, rather than enforcing an equal number of epochs. The geological transfer test uses a single fitted model per architecture and seed across six training maps (14 trajectories per map). Two separate development maps supply eight trajectories each, while the four same-family and two rotated-channel test maps supply eight trajectories each. No fitting on test maps is performed; their permeability is available to the numerical solver and neural inputs. The shared-model fits use 16 epochs, corresponding to 576 updates. This is a permeability transfer experiment with known geometry and well locations.

For the controlled refinement study, each grid and family is fitted independently with 16 training trajectories, 20 epochs, 160 sampled transitions per epoch and batches of eight (400 updates). A single checkpoint per seed is used for both interval regimes, with one-, two- and three-control-interval training-window sampling probabilities of 0.40, 0.20 and 0.40. The deployment seed is selected by development loss before final scoring, while results across all three seeds are retained. The final accuracy--runtime comparison uses this development-selected checkpoint, not a retrospectively selected test seed.

\subsection{Learned and numerical comparators}
\label{app:comparison_details}
Table~\ref{tab:learned_comparators} summarizes the neural models in Section~\ref{sec:comparators}. The FluxNet-D comparator is a reservoir adaptation of the sender- and receiver-conditioned conservative allocation head of FluxNet~\cite{lan2026fluxnet}, with explicit injection and production destinations and the same endpoint correction used by the other conservative heads. It is not a reproduction of the published FluxNet benchmark tasks. The direct spatial predictor uses a cell increment head and producer-centered feature pooling; its hydraulic and goal-oriented variants control for the effect of additional physical inputs and task-specific supervision. The goal-oriented variant uses training-only finite-difference production sensitivities and a short autoregressive cumulative-production objective. The routing hybrid retains the dual routing head but combines its endpoint with the frozen numerical endpoint through a learned scalar mixing weight. The frozen-input FluxNet-D model receives the same frozen endpoint features without using the numerical endpoint as its additive base. All main comparisons use closely matched convolutional encoders, parameter budgets and endpoint objectives, except for the explicitly identified goal-oriented objective. In the principal small-grid equal-information comparison, HDF, the routing hybrid, hydraulic FluxNet-D and frozen-input FluxNet-D contain 47,374, 47,199, 47,054 and 47,630 parameters, respectively.

\begin{table}[!htbp]
\centering\small
\caption{Principal learned comparators. FF denotes the frozen-flow numerical endpoint.}
\label{tab:learned_comparators}
\begin{tabular}{@{}p{.29\linewidth}p{.65\linewidth}@{}}
\hline
Method & Output representation and numerical information\\
\hline
Spatial direct & Direct cell and well prediction with joint capacity/budget correction.\\
Hydraulic direct & Spatial direct with initial hydraulic features.\\
Goal-oriented direct & Direct prediction with additional production-sensitive training.\\
FluxNet-D & Dual sender/receiver allocation with endpoint correction.\\
Hydraulic FluxNet-D & FluxNet-D with initial hydraulic features.\\
Frozen-input FluxNet-D & Hydraulic FluxNet-D with FF endpoint inputs.\\
Routing hybrid & Convex combination of FF and dual routing endpoints.\\
HDF (proposed) & Joint zero-sum direct residual about FF.\\
\hline
\end{tabular}
\end{table}

In the supporting tables, $P_j$ denotes the fixed-update method using $j$ pressure configurations per prediction interval; $P_1$ is frozen flow. The adaptive method recalculates pressure when
\begin{equation}
 \max_i\frac{|\lambda_t(S_{w,i})-\lambda_t(S_{w,i}^{\mathrm{last}})|}{\lambda_t(S_{w,i}^{\mathrm{last}})}>\epsilon_\lambda,
 \label{eq:mobility_trigger}
\end{equation}
where $S_w^{\mathrm{last}}$ is the saturation at the previous pressure calculation and $\epsilon_\lambda$ is the relative mobility-change threshold. Two operating points are evaluated. For the single-cell experiments, the main tolerance is selected from 0.025, 0.05, 0.10, 0.20 and 0.40 by minimizing relative development production error under an average four-configuration budget; the tighter comparison uses 0.025. For refinement, two distinct tolerances from 0.0125, 0.025, 0.05, 0.10 and 0.20 are selected separately by grid, family and maximum interval, first minimizing excess over average budgets of four and eight pressure configurations per event, then minimizing the summed development production RMSE. All numerical methods respect the prescribed control and forecast boundaries. At $128\times128$, a single adaptive threshold of 0.10 is used for both prediction intervals, as recorded in the evaluation lock; fixed-update methods beyond frozen flow are not evaluated.

\subsection{Additional metrics and physical replay}
\label{app:metric_details}
The principal production error is defined in Eq.~\eqref{eq:metric_prod}. The common observation times are separated by $3/32$ PV injected (2.25 in the simulation time scale).

Saturation RMSE averages squared saturation differences over cells, trajectories, common times and applicable seeds. Terminal errors, interval water-rate and water-cut errors, near-producer saturation errors and regional water-volume errors provide complementary diagnostics. Rate and cut errors compare predictions and reference volumes on matching event boundaries and are weighted by event duration. Breakthrough uses the 30\% water-cut threshold with interpolation between interval observation times; in the single-cell tests reference crossing times use volumes over the basic control intervals, while in the refinement study they use the matching event volumes. For both, missed and spurious crossings are recorded separately. Its temporal resolution depends on the interval regime. Near-well diagnostics use producer cells and neighboring regions for the single-cell configurations and physically defined neighborhoods for the refinement cases.

Global accounting is checked at each event and cumulatively using the water budget in Eq.~\eqref{eq:endpoint_budget}, its complementary oil balance, and the cell and extraction limits. Raw residual closure and the magnitude of the capacity correction are also recorded. To measure the size of the learned correction before capacity adjustment, we divide the sum of the absolute cell and well volume corrections by the sum of the absolute volume changes in the frozen-flow transition, taking the produced-water volumes as zero at the start of each interval. The ratio is averaged over prediction intervals for each fit. These diagnostics distinguish a small learned correction from large corrective postprocessing.

In the refinement study, the physical replay described in Section~\ref{sec:metrics} is performed on selected independent cases at $64\times64$. Its runtime is excluded from forecast timings.

\subsection{Timing, solver selection and uncertainty}
\label{app:timing_details}
The single-cell comparison uses isolated single-thread timing on one common development case per control family. The controlled refinement timing uses four common development cases, one warm-up and three timed repeats, in batch-one and batch-four conditions. Batch-four latency is distinguished from throughput per forecast. Median wall times per forecast across the three repeated fixture averages are used for the refinement frontiers. Model loading and reusable pressure setup are excluded from recurring runtime and accounted for separately. Measurements were obtained on an Intel Core i9-14900HX host under Linux/WSL2, with BLAS and PyTorch threads restricted to one for isolated CPU timing. The $128\times128$ extension uses the same recorded CPU model and single-thread timing conditions, with three repeats on four development cases; the full reference is timed once per repeat for both interval regimes. No GPU acceleration is claimed.

To avoid measuring acceleration relative to an unnecessarily expensive numerical implementation, the refinement experiments compare four shared pressure backends in preliminary pilots: cold sparse direct solution, warm-started direct solution, direct factorization with cached ordering, and warm-started preconditioned conjugate gradients~\cite{hestenes1952} using a static permeability-based factor. Backends must agree with the cold reference and satisfy the registered pressure-divergence criterion ($3\times10^{-8}$ in reference-cell pore volumes per unit of scaled time); the iterative solver uses a relative linear tolerance of $10^{-10}$. The fastest eligible backend at each of the original refinement grids and geological families is then used for all numerical and hybrid methods. The $128\times128$ extension uses the preconditioned conjugate-gradient backend, verified in a feasibility pilot. Reuse of sparsity, pressure context and compiled transport operations is not restricted to HDF. Pressure configurations, actual linear systems and Krylov iterations are counted separately. Reference temporal sensitivity is checked on two development trajectories per admitted setting up to $64\times64$ using CFL safety factors 0.75, 0.375 and 0.1875; no corresponding sensitivity or physical replay experiment is reported at $128\times128$. Hence the measured approximation error is interpreted relative to the selected discrete reference, rather than as an error against an exact continuum solution.

The single-cell paired uncertainty estimates resample complete evaluation trajectories~\cite{efron1993} with the three observed seeds held fixed. This measures sensitivity to the sampled control and initial-state cases, not uncertainty over a population of geologies or training initializations. The refinement study reports the pooled error and retains all seed-wise scores alongside the deployment checkpoint result in the accompanying data; repeated timing measurements characterize timing variability only. A method is dominated if another tested method is at least as accurate and at least as fast, with strict improvement in at least one metric. The prescribed production-error thresholds of 0.01\%, 0.025\% and 0.05\% of reservoir pore volume are used for comparison rather than as industry standards; saturation accuracy is evaluated separately.

The setup cost of HDF includes training and development reference trajectories, numerical feature and frozen-endpoint preparation, and the three fits used for deployment seed selection. Break-even workloads use consistent CPU-time units and are rounded up to the next integer forecast.

\clearpage
\section{Supporting results}
\label{app:supporting_results}

\subsection{Architectural comparisons and uncertainty}
\label{app:accuracy_details}
\begin{figure}[!htbp]
\centering
\includegraphics[width=.90\linewidth]{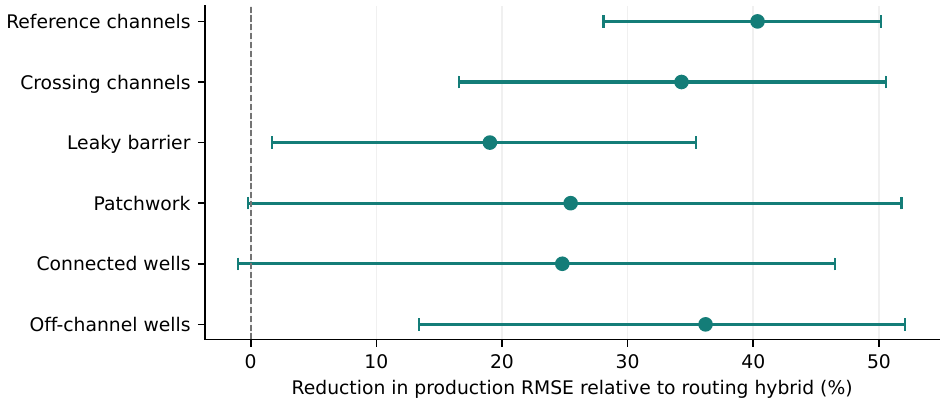}
\caption{Paired percentage reduction in autonomous cumulative production RMSE of HDF relative to the routing hybrid on the six small-grid test datasets. Positive values favor HDF. Horizontal bars are 95\% trajectory-bootstrap intervals conditional on the three fitted seeds.}
\label{fig:paired_gains}
\end{figure}

Table~\ref{tab:direct_errors} supplements the principal comparison in Table~\ref{tab:forecast_errors} with the direct CNN variants. HDF improves on the routing hybrid in 17 of the 18 individual reservoir--seed comparisons on the small-grid test simulations. Figure~\ref{fig:paired_gains} shows the paired uncertainty in these gains. The intervals for the connected-well and patchwork configurations include zero. On the synthetic and SPE10-derived $32\times32$ grids, the direct residual improves short-interval production RMSE by 57.6\% and 44.8\%, respectively, relative to the routing hybrid. The two hybrids differ in their gate, scaling and output parameterization, so the comparison concerns the complete architectures.

\begin{table}[!htbp]
\centering\small
\caption{Cumulative per-well production RMSE for the direct CNN variants and HDF on the same independent test datasets as Table~\ref{tab:forecast_errors}. Volumes are in units of $1/144$ reservoir pore volume. Dashes indicate comparisons not evaluated.}
\label{tab:direct_errors}
\begin{tabular}{@{}llrrr@{}}
\hline
Reservoir & Interval & Hydraulic direct & Goal-oriented direct & HDF \\
\hline
Reference channels & Short & 0.1908 & 0.2097 & 0.0111 \\
Crossing channels & Short & 0.2719 & 0.3214 & 0.0149 \\
Leaky barrier & Short & 0.1482 & 0.2051 & 0.0120 \\
Patchwork & Short & 0.2174 & 0.2602 & 0.0127 \\
Connected wells & Short & 0.1863 & 0.3183 & 0.0135 \\
Off-channel wells & Short & 0.1955 & 0.2739 & 0.0135 \\
Synthetic channels & Short & 0.4053 & -- & 0.0223 \\
SPE10 crop & Short & 0.4007 & -- & 0.0241 \\
Reference channels & Long & 0.2155 & 0.2181 & 0.0298 \\
Patchwork & Long & 0.2702 & 0.3075 & 0.0207 \\
SPE10 crop & Long & 0.3922 & -- & 0.0605 \\

\end{tabular}
\end{table}

\subsection{State accuracy, physical replay and volume accounting}
\label{app:physical_details}
\begin{figure}[!htbp]
\centering
\includegraphics[width=.98\linewidth]{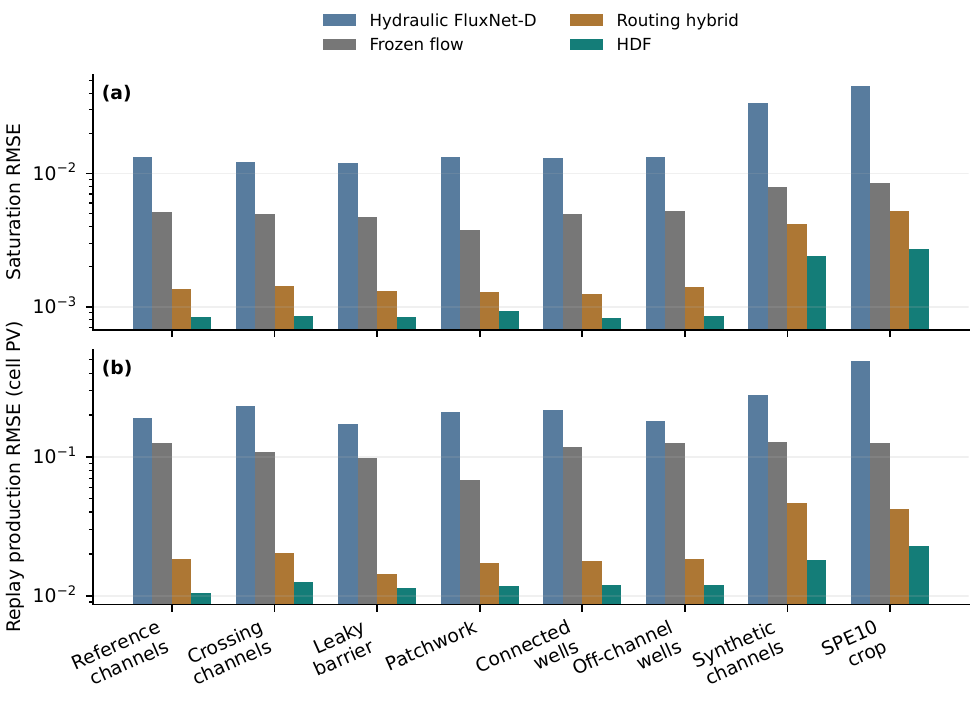}
\caption{Short-interval test results: (a) global saturation RMSE and (b) cumulative per-well water-production RMSE under common physical replay. Both panels use logarithmic error axes. Replay advances each autonomous predicted state independently with the reference solver, replacing only the production readout for evaluation. All comparisons refer to the same cases within each reservoir.}
\label{fig:state_replay}
\end{figure}

In the six small-grid configurations, HDF reduces the physical replay production error of the routing hybrid by approximately 20--43\%. For the SPE10-derived crop, replay RMSE is 0.1267 for frozen flow, 0.0419 for the routing hybrid and 0.0229 for HDF. Midpoint achieves a saturation RMSE of 0.0008 and a rate RMSE of 0.0012 in this setting. Figure~\ref{fig:state_replay} gives the short-interval state and replay errors.

The physical audit of the fixed-reservoir, data-efficiency and geological generalization experiments shows a maximum corrected capacity excess of $6.68\times10^{-8}$ reference-cell pore volumes across 634 evaluated model/seed/scope records. The maximum absolute single-event and cumulative phase-balance residuals are $2.54\times10^{-5}$ and $1.11\times10^{-4}$, respectively. For HDF the largest raw residual-sum error is $8.35\times10^{-7}$, consistent with finite-precision arithmetic in the joint zero-sum construction. The mean of the per-fit mean residual magnitudes is 1.33\% of the joint $L^1$ volume change in the frozen numerical transition; the largest recorded event ratio is 12.57\%. The largest per-fit mean capacity-repair magnitude is $7.48\times10^{-6}$ of the injected volume. Thus the learned correction is generally small relative to the numerical transition, and the accuracy gain is not obtained through a large capacity repair. These checks verify global phase-volume accounting and endpoint admissibility; they do not prove local flux consistency of the learned residual.

The physical replay on two selected final trajectories per family at $64\times64$ also gives lower event-level physical production error for HDF than for frozen flow in both interval regimes. Midpoint gives lower replay error than either method. The refinement physical audit records no corrected cell or well-volume bound violations for HDF and a maximum cumulative phase-balance residual of $2.91\times10^{-5}$\% of domain pore volume.

\subsection{Training subsets and geological transfer}
\label{app:data_results}
The number of reference trajectories needed to approach the full-data HDF result is less consistent. On the reference channelized field the first and second draws require 104 and 208 trajectories, respectively, to attain an error within 5\% of the 208-trajectory result. On patchwork, the corresponding counts are 16 and 104. A small training dataset is therefore sufficient to remove a large fraction of the frozen-flow error, whereas obtaining the last increment of accuracy depends on the reservoir and sampled subset. The full-data results of this experiment are distinct from the main architectural benchmark because the optimizer budget is held fixed across fractions. The comparison demonstrates reduced requirements for labeled endpoint trajectories relative to the tested standalone neural surrogates, not an advantage over numerical methods that require no training at all.

Table~\ref{tab:transfer_errors} gives production and saturation errors for the shared-model geological transfer experiment, including the conventional numerical pressure-update strategies.

\begin{table}[!htbp]
\centering\small
\caption{Zero-shot geological transfer. Root-mean-square aggregation of realization-level RMSEs for the four same-family and two distinct-family test maps. Production RMSE is in reference-cell pore volumes; saturation RMSE is dimensionless. All forecasts use fresh control schedules and known well locations.}
\label{tab:transfer_errors}
\setlength{\tabcolsep}{6pt}
\begin{tabular}{@{}lrrrr@{}}
\hline
& \multicolumn{2}{c}{Same family} & \multicolumn{2}{c}{Distinct family}\\
\cline{2-3}\cline{4-5}
Method & Production & Saturation & Production & Saturation\\
\hline
Hydraulic FluxNet-D & 0.8751 & 0.0584 & 0.6876 & 0.0769 \\
Hydraulic direct & 1.0933 & 0.0565 & 1.0022 & 0.0767 \\
Frozen flow & 0.1276 & 0.0050 & 0.0899 & 0.0045 \\
$P_4$ & 0.0211 & 0.0010 & 0.0136 & 0.0010 \\
$P_8$ & 0.0068 & 0.0005 & 0.0042 & 0.0005 \\
Midpoint & 0.0080 & 0.0004 & 0.0065 & 0.0003 \\
HDF & 0.0342 & 0.0027 & 0.0440 & 0.0030 \\

\end{tabular}
\end{table}

\subsection{Refinement results and numerical sensitivity}
\label{app:scaling_details}
Table~\ref{tab:refinement} lists production errors and median runtimes across the seven refinement geometries, including the pooled HDF results from three training seeds. The selected deployment checkpoint is used in the runtime and threshold comparisons. In all four $64\times64$ configurations, midpoint has smaller global saturation errors than HDF (0.0008--0.0042 compared with 0.0048--0.0150). Even $P_2$ yields a smaller saturation RMSE than HDF in these settings.

\begin{table}[!htbp]
\centering
\caption{Refinement results: production RMSE (\% PV) and median individual forecast runtime (ms). FF: frozen flow; MP: midpoint. HDF uses the validation-selected model; pooled results use all three initializations.}
\label{tab:refinement}
\small
\setlength{\tabcolsep}{3.3pt}
\begin{tabular}{@{}lrr rrrr rrr@{}}
\hline
& & & \multicolumn{4}{c}{Production RMSE} & \multicolumn{3}{c}{Runtime}\\
\cline{4-7}\cline{8-10}
Family & Side & $\tau_{\max}$ & FF & HDF & MP & HDF pooled & FF & HDF & MP\\
\hline
Channels & 16 & 0.75 & 0.0712 & 0.0275 & 0.0062 & 0.0219 & 6.6 & 23.0 & 11.8 \\
 &  & 2.25 & 0.2064 & 0.0464 & 0.0087 & 0.0451 & 3.4 & 9.9 & 5.5 \\
 & 32 & 0.75 & 0.0888 & 0.0442 & 0.0028 & 0.0348 & 25.4 & 53.3 & 44.0 \\
 &  & 2.25 & 0.2444 & 0.0490 & 0.0106 & 0.0458 & 12.9 & 21.9 & 22.7 \\
 & 64 & 0.75 & 0.1028 & 0.0427 & 0.0045 & 0.0418 & 92.6 & 171.6 & 166.0 \\
 &  & 2.25 & 0.2779 & 0.0442 & 0.0162 & 0.0463 & 53.9 & 86.8 & 96.0 \\
\hline
SPE10-derived & 16 & 0.75 & 0.0556 & 0.0219 & 0.0031 & 0.0195 & 6.6 & 21.8 & 11.7 \\
 &  & 2.25 & 0.1471 & 0.0353 & 0.0075 & 0.0346 & 3.2 & 10.4 & 5.4 \\
 & 32 & 0.75 & 0.0759 & 0.0275 & 0.0031 & 0.0220 & 27.7 & 54.9 & 48.7 \\
 &  & 2.25 & 0.1898 & 0.0383 & 0.0181 & 0.0424 & 14.1 & 25.1 & 27.6 \\
 & 64 & 0.75 & 0.0910 & 0.0219 & 0.0050 & 0.0299 & 121.4 & 184.7 & 203.5 \\
 &  & 2.25 & 0.2179 & 0.0499 & 0.0265 & 0.0490 & 66.9 & 106.8 & 122.6 \\
 & 128 & 0.75 & 0.1001 & 0.0295 & 0.0069 & 0.0341 & 740.7 & 1024.9 & 1240.7 \\
 &  & 2.25 & 0.2363 & 0.0696 & 0.0350 & 0.0668 & 515.4 & 625.3 & 876.8 \\

\end{tabular}
\end{table}

Up to $64\times64$, at 0.05\% of domain pore volume, HDF is the fastest tested batch-one method in five refinement settings, including three at $64\times64$. At 0.025\%, only the short-interval $64\times64$ SPE10-derived case favors HDF. Its selected-checkpoint error is 0.0219\%, whereas the pooled HDF error is 0.0299\%, illustrating sensitivity to training initialization. At the 0.05\% target in this case, $P_2$ requires 192.1~ms, compared with 184.7~ms for HDF. Under the registered 200~ms latency cap, HDF is the most accurate tested production method in this particular case.

The runtime ratios for channels fall from 1.95 to 1.03 at the short interval and from 1.79 to 0.90 at the longer interval between $16\times16$ and $64\times64$. A batch-one crossover is observed at $32\times32$ for both long-interval configurations and at $64\times64$ for the short SPE10-derived interval. On the $64\times64$ grids, HDF uses 15 pressure configurations per short-interval forecast compared with 30 for midpoint; the network requires approximately 65~ms per forecast. At the longer interval, the corresponding median configuration counts are 6.5 and 13, with approximately 30~ms spent in neural evaluation. Descriptive power-law fits to HDF wall time versus cell count over the three original resolutions ($16\times16$ to $64\times64$) yield exponents of approximately 0.72--0.84, whereas the pressure and network components have exponents of 0.87--0.95 and 0.63--0.65, respectively. Transport costs increase more rapidly (1.55--1.71). These fits summarize the measured costs over the three grid sizes. The batch-four comparison uses throughput per forecast rather than batch completion latency. Figure~\ref{fig:refinement_scaling}(a) uses the repetition-level ratio estimates and repeat ranges, rather than ratios formed from separately aggregated median times; the ranges indicate uncertainty in the short channel case. In panel (b), the remainder is calculated from the median total time minus the plotted median components (subject to rounding and nonadditivity of medians).

The crossover survives shared numerical optimization in a subset of the larger-grid cases, but the improvement is smaller than in the single-cell experiments. Cached direct solution is selected at $16\times16$, and preconditioned conjugate gradients at $32\times32$ and $64\times64$. In the $64\times64$ pressure pilots, the latter reduces elapsed time from 4.15 to 1.03~s (channels) and from 5.20 to 1.64~s (SPE10-derived), with maximum saturation differences below $7.5\times10^{-11}$ relative to the legacy implementation. Both HDF and the conventional methods benefit from these changes. With the optimized backend, at $64\times64$ HDF speedups relative to the fully pressure-updated reference range from 15 to 41, but its time savings relative to midpoint are only 9--13\% in the three favorable batch-one settings. It is also 52--85\% slower than frozen flow in the four $64\times64$ settings. Consequently, the hybrid trades part of the one-pressure approximation's computational saving for additional accuracy. No extrapolation to operational-scale models is implied by these timings.

At $128\times128$, the validation-selected HDF model has production RMSEs of 0.0295\% and 0.0696\% of domain pore volume, versus 0.0341\% and 0.0668\% when all three seeds are pooled. Its global saturation RMSEs are 0.0084 and 0.0199, versus 0.0015 and 0.0060 for midpoint. The corresponding adaptive pressure-update errors (threshold 0.10) are 0.0166\% and 0.0171\% for production, and 0.0013 in both cases for saturation. Its median individual runtimes are 3.79 and 3.94~s. HDF is approximately 50--82 times faster than the fully pressure-updated reference, but this comparison is not at equal accuracy. The maximum absolute event water-balance residual across the HDF fits is $1.14\times10^{-5}$\% of reservoir pore volume. The additional grid uses the same recorded CPU model as the original benchmarks. Figure~\ref{fig:refinement_scaling}(a) includes the observed ranges of paired ratios over the three timing repeats, not statistical uncertainty across reservoirs. No conclusion about a broader population of geological models is drawn from the single extended domain.

\paragraph{Reference discretization.}
The reference refinement checks further qualify the interpretation of the small production errors. At $64\times64$, refining the reference transport timestep changes the production RMSE on the development probes by approximately 0.0034--0.0043\% of domain pore volume. This is comparable to the short-interval midpoint errors. In addition, the reference production differences between $32\times32$ and $64\times64$ on representative refinement probes are approximately 0.179\% (channels) and 0.436\% (SPE10-derived), exceeding the corresponding hybrid approximation errors. These diagnostics compare different discretizations on selected cases; they do not supply a bound on continuum error. The preceding accuracy comparisons are therefore interpreted strictly as agreement with the selected discrete reference at each resolution.

\subsection{Detailed computational cost comparison}
\label{app:amortization_details}
For HDF and the fastest numerical alternative meeting the same specified production-error target, the nominal break-even forecast count is $T_{\mathrm{setup}}/(T_{\mathrm{num}}-T_{\mathrm{HDF}})$, where $T_{\mathrm{setup}}$ is the initial cost and $T_{\mathrm{num}}$ and $T_{\mathrm{HDF}}$ are the costs per forecast. A favorable break-even workload exists only if HDF meets the target and its recurring forecast cost is lower.

Unlike the reduced-pressure numerical methods, HDF incurs an initial cost for generating reference data, preparing the numerical inputs and training the network. The additional CPU preparation cost, including the three fits used for deployment checkpoint selection, is approximately 350~s for the $64\times64$ channel family and 379~s for the corresponding SPE10-derived geometry. The relevant comparison is between HDF and the fastest eligible conventional numerical alternative that meets the same prescribed production-error threshold, not necessarily the full reference. At $128\times128$, the additional preparation cost is 2,497 CPU seconds (1,659 for training and development reference generation, 37 for feature preparation and 801 for the three network fits). Table~\ref{tab:amortization} gives the favorable combinations of prescribed individual-forecast production thresholds among the methods tested at each resolution.

\begin{table}[!htbp]
\centering
\caption{Break-even forecast counts at favorable production-error targets (\% PV). Setup includes reference generation, feature preparation and three network fits.}
\label{tab:amortization}
\small
\begin{tabular}{@{}lrrr lrr@{}}
\hline
Family & Side & $\tau_{\max}$ & Target (\%) & Comparator & Setup (s) & Forecasts\\
\hline
Channels & 32 & 2.25 & 0.050 & Midpoint & 91.6 & 124,503 \\
Channels & 64 & 2.25 & 0.050 & Midpoint & 350.2 & 38,419 \\
SPE10-derived & 32 & 2.25 & 0.050 & Midpoint & 94.1 & 37,946 \\
SPE10-derived & 64 & 0.75 & 0.025 & Midpoint & 379.0 & 20,176 \\
SPE10-derived & 64 & 0.75 & 0.050 & $P_2$ & 379.0 & 50,885 \\
SPE10-derived & 64 & 2.25 & 0.050 & Midpoint & 379.0 & 23,928 \\
SPE10-derived & 128 & 0.75 & 0.050 & Midpoint & 2497.2 & 11,594 \\

\end{tabular}
\end{table}

\begin{figure}[!htbp]
\centering
\includegraphics[width=\linewidth]{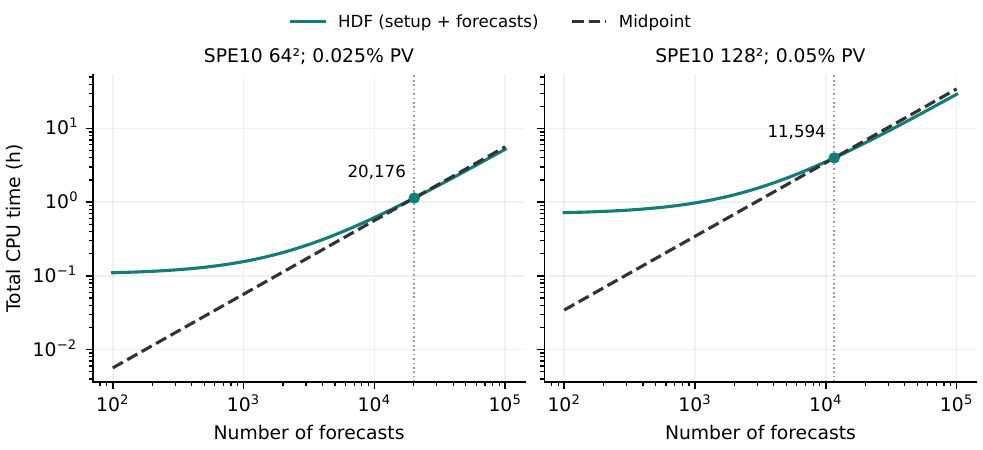}
\caption{Cumulative CPU cost for short-interval SPE10-derived forecasts at two resolutions and the indicated error targets. HDF includes the initial preparation cost. Intersections mark break-even workloads.}
\label{fig:amortization}
\end{figure}

The nominal break-even workload is about 20,200--50,900 forecasts in the four favorable $64\times64$ threshold comparisons. On the $128\times128$ grid, HDF at the shorter interval meets the 0.05\% target and saves approximately 0.215 CPU seconds per forecast relative to midpoint, giving 11,594 forecasts to break even. This comparison also satisfies a saturation RMSE limit of 0.01 for both methods. Figure~\ref{fig:amortization} illustrates the cumulative cost at the shorter interval for two resolutions and their respective favorable targets. At $128\times128$, the estimated cost at 100,000 forecasts is 29.16 CPU hours for HDF and 34.45 for midpoint. At the longer interval, a comparison permitting production and saturation errors up to the measured HDF values gives a break-even count of 9,930 forecasts, but HDF fails the prescribed production targets and the 0.01 saturation limit. This case is therefore excluded from Table~\ref{tab:amortization}.

These estimates apply to the selected checkpoint, tested solver implementation and workload. They are conditional on model reuse and accuracy requirements; additional numerical alternatives at the extended resolution, stricter saturation or water-cut tolerances, retraining for new reservoirs, or alternative computational hardware may remove favorable operating points. The measured savings motivate consideration in repeated-forecast applications, rather than replacement of numerical simulation for isolated forecasts.

\bibliographystyle{unsrt}
\bibliography{references}

@article{christie2001spe10,
  author = {Christie, M. A. and Blunt, M. J.},
  title = {Tenth {SPE} Comparative Solution Project: A Comparison of Upscaling Techniques},
  journal = {SPE Reservoir Evaluation \& Engineering},
  year = {2001},
  volume = {4},
  number = {4},
  pages = {308--317},
  note = {doi: 10.2118/72469-PA}
}

@inproceedings{lan2026fluxnet,
  author = {Lan, Z. and Li, J. and Wang, L. and Wang, J.},
  title = {{FluxNet}: Learning Capacity-Constrained Local Transport Operators for Conservative and Bounded {PDE} Surrogates},
  booktitle = {Proceedings of the International Conference on Machine Learning},
  series = {Proceedings of Machine Learning Research},
  volume = {306},
  pages = {62530--62559},
  year = {2026},
  url = {https://proceedings.mlr.press/v306/lan26c.html}
}

@book{aziz1979,
  author = {Aziz, Khalid and Settari, Anton{\'i}n},
  title = {Petroleum Reservoir Simulation},
  publisher = {Applied Science Publishers},
  address = {London},
  year = {1979}
}

@book{lie2019,
  author = {Lie, Knut-Andreas},
  title = {An Introduction to Reservoir Simulation Using {MATLAB/GNU Octave}: User Guide for the {MATLAB} Reservoir Simulation Toolbox ({MRST})},
  publisher = {Cambridge University Press},
  year = {2019},
  note = {doi: 10.1017/9781108591416}
}

@article{corey1954,
  author = {Corey, A. T.},
  title = {The Interrelation Between Gas and Oil Relative Permeabilities},
  journal = {Producers Monthly},
  volume = {19},
  pages = {38--41},
  year = {1954}
}

@article{buckley1942,
  author = {Buckley, S. E. and Leverett, M. C.},
  title = {Mechanism of Fluid Displacement in Sands},
  journal = {Transactions of the AIME},
  volume = {146},
  pages = {107--116},
  year = {1942},
  note = {doi: 10.2118/942107-G}
}

@incollection{aarnes2007,
  author = {Aarnes, J{\o}rg E. and Gimse, Tore and Lie, Knut-Andreas},
  title = {An Introduction to the Numerics of Flow in Porous Media using {Matlab}},
  booktitle = {Geometric Modelling, Numerical Simulation, and Optimization: Applied Mathematics at {SINTEF}},
  publisher = {Springer},
  pages = {265--306},
  year = {2007}
}

@article{lie2012,
  author = {Lie, Knut-Andreas and Krogstad, Stein and Ligaarden, Ingeborg Skjelkv{\aa}le and Natvig, Jostein Roald and Nilsen, Halvor M{\o}ll and Skaflestad, B{\aa}rd},
  title = {Open-source {MATLAB} implementation of consistent discretisations on complex grids},
  journal = {Computational Geosciences},
  volume = {16},
  pages = {297--322},
  year = {2012},
  note = {doi: 10.1007/s10596-011-9244-4}
}

@article{elfwing2018,
  author = {Elfwing, Stefan and Uchibe, Eiji and Doya, Kenji},
  title = {Sigmoid-weighted linear units for neural network function approximation in reinforcement learning},
  journal = {Neural Networks},
  volume = {107},
  pages = {3--11},
  year = {2018},
  note = {doi: 10.1016/j.neunet.2017.12.012}
}

@inproceedings{he2016,
  author = {He, Kaiming and Zhang, Xiangyu and Ren, Shaoqing and Sun, Jian},
  title = {Deep Residual Learning for Image Recognition},
  booktitle = {Proceedings of the IEEE Conference on Computer Vision and Pattern Recognition},
  pages = {770--778},
  year = {2016},
  note = {doi: 10.1109/CVPR.2016.90}
}

@inproceedings{yu2016,
  author = {Yu, Fisher and Koltun, Vladlen},
  title = {Multi-Scale Context Aggregation by Dilated Convolutions},
  booktitle = {International Conference on Learning Representations},
  year = {2016},
  note = {arXiv:1511.07122}
}

@inproceedings{loshchilov2019,
  author = {Loshchilov, Ilya and Hutter, Frank},
  title = {Decoupled Weight Decay Regularization},
  booktitle = {International Conference on Learning Representations},
  year = {2019},
  note = {arXiv:1711.05101}
}

@inproceedings{loshchilov2017,
  author = {Loshchilov, Ilya and Hutter, Frank},
  title = {{SGDR}: Stochastic Gradient Descent with Warm Restarts},
  booktitle = {International Conference on Learning Representations},
  year = {2017},
  note = {arXiv:1608.03983}
}

@article{hestenes1952,
  author = {Hestenes, Magnus R. and Stiefel, Eduard},
  title = {Methods of Conjugate Gradients for Solving Linear Systems},
  journal = {Journal of Research of the National Bureau of Standards},
  volume = {49},
  number = {6},
  pages = {409--436},
  year = {1952},
  note = {doi: 10.6028/jres.049.044}
}

@book{efron1993,
  author = {Efron, Bradley and Tibshirani, Robert J.},
  title = {An Introduction to the Bootstrap},
  publisher = {Chapman \& Hall},
  year = {1993}
}

@article{tchelepi2007,
  author = {Tchelepi, Hamdi A. and Jenny, Patrick and Lee, Seong Hee and Wolfsteiner, Christian},
  title = {Adaptive Multiscale Finite-Volume Framework for Reservoir Simulation},
  journal = {SPE Journal},
  year = {2007}, volume = {12}, number = {2}, pages = {188--195},
  note = {doi: 10.2118/93395-PA}
}

@article{wen2022,
  author = {Wen, Gege and Li, Zongyi and Azizzadenesheli, Kamyar and Anandkumar, Anima and Benson, Sally M.},
  title = {{U-FNO}---An enhanced Fourier neural operator-based deep-learning model for multiphase flow},
  journal = {Advances in Water Resources}, year = {2022}, volume = {163}, pages = {104180},
  note = {doi: 10.1016/j.advwatres.2022.104180}
}

@article{zhang2022fno,
  author = {Zhang, Kai and Zuo, Yuande and Zhao, Hanjun and Ma, Xiaopeng and Gu, Jianwei and Wang, Jian and Yang, Yongfei and Yao, Chuanjin and Yao, Jun},
  title = {Fourier Neural Operator for Solving Subsurface Oil/Water Two-Phase Flow Partial Differential Equation},
  journal = {SPE Journal}, year = {2022}, volume = {27}, number = {3}, pages = {1815--1830},
  note = {doi: 10.2118/209223-PA}
}

@article{du2023,
  author = {Du, Shuyi and Zhang, Jingyan and Yue, Ming and Xie, Chiyu and Wang, Yuhe and Song, Hongqing},
  title = {A novel sequential-based hybrid approach incorporating physical modeling and deep learning for multiphase subsurface flow simulation},
  journal = {Gas Science and Engineering}, year = {2023}, pages = {205093},
  note = {doi: 10.1016/j.jgsce.2023.205093}
}

@article{trifonov2025,
  author = {Trifonov, Vladislav and Illarionov, Egor and Voskresenskii, Anton and Petrosyants, Musheg and Katterbauer, Klemens},
  title = {Hybrid solver with deep learning for transport problem in porous media},
  journal = {Discover Geoscience}, year = {2025}, volume = {3}, pages = {33},
  note = {doi: 10.1007/s44288-025-00132-7}
}

@article{aslam2026,
  author = {Aslam, B. and Li, H. and Yan, B.},
  title = {Hybrid Multiscale Reservoir Simulation Using Super-Resolution Deep Learning for Well-Control Optimization},
  journal = {Mathematical Geosciences}, year = {2026},
  note = {doi: 10.1007/s11004-026-10333-6}
}

@article{kochkov2021,
  author = {Kochkov, Dmitrii and Smith, Jamie A. and Alieva, Ayya and Wang, Qing and Brenner, Michael P. and Hoyer, Stephan},
  title = {Machine learning-accelerated computational fluid dynamics},
  journal = {Proceedings of the National Academy of Sciences}, year = {2021}, volume = {118}, number = {21}, pages = {e2101784118},
  note = {doi: 10.1073/pnas.2101784118}
}

@article{jenny2005,
  author = {Jenny, P. and Lee, S. H. and Tchelepi, H. A.},
  title = {Adaptive multiscale finite-volume method for multiphase flow and transport in porous media},
  journal = {Multiscale Modeling \& Simulation},
  year = {2005}, volume = {3}, number = {1}, pages = {50--64},
  note = {doi: 10.1137/030600795}
}

@article{hajibeygi2012,
  author = {Hajibeygi, H. and Lee, S. H. and Lunati, I.},
  title = {Accurate and efficient simulation of multiphase flow in a heterogeneous reservoir with error estimate and control in the multiscale finite-volume framework},
  journal = {SPE Journal},
  year = {2012}, volume = {17}, number = {4}, pages = {1071--1083},
  note = {doi: 10.2118/141954-PA}
}

@article{klemetsdal2020,
  author = {Klemetsdal, {\O}. A. and Lie, K.-A.},
  title = {Dynamic coarsening and local reordered nonlinear solvers for simulating transport in porous media},
  journal = {SPE Journal},
  year = {2020}, volume = {25}, number = {4}, pages = {2021--2040},
  note = {doi: 10.2118/201089-PA}
}

@article{wen2023,
  author = {Wen, Gege and Li, Zongyi and Long, Qirui and Azizzadenesheli, Kamyar and Anandkumar, Anima and Benson, Sally M.},
  title = {Real-time high-resolution {CO$_2$} geological storage prediction using nested {Fourier} neural operators},
  journal = {Energy \& Environmental Science},
  year = {2023}, volume = {16}, pages = {1732--1741},
  note = {doi: 10.1039/D2EE04204E}
}

@article{alpak2023,
  author = {Alpak, Faruk O. and Vamaraju, Janaki and Jennings, James W. and Pawar, Suraj and Devarakota, Pandu and Hohl, Detlef},
  title = {Augmenting deep residual surrogates with {Fourier} neural operators for rapid two-phase flow and transport simulations},
  journal = {SPE Journal},
  year = {2023}, volume = {28}, number = {6}, pages = {2982--3003},
  note = {doi: 10.2118/217441-PA}
}

@article{badawi2025,
  author = {Badawi, D. and Gildin, E.},
  title = {Neural operator-based proxy for reservoir simulations considering varying well settings, locations, and permeability fields},
  journal = {Computers \& Geosciences},
  year = {2025}, volume = {196}, pages = {105826},
  note = {doi: 10.1016/j.cageo.2024.105826}
}

@article{jiang2024,
  author = {Jiang, Z. and Zhu, M. and Lu, L.},
  title = {{Fourier-MIONet}: {Fourier}-enhanced multiple-input neural operators for multiphase modeling of geological carbon sequestration},
  journal = {Reliability Engineering \& System Safety},
  year = {2024}, volume = {251}, pages = {110392},
  note = {doi: 10.1016/j.ress.2024.110392}
}

@article{diab2024,
  author = {Diab, W. and Al Kobaisi, M.},
  title = {{U-DeepONet}: {U-Net} enhanced deep operator network for geologic carbon sequestration},
  journal = {Scientific Reports},
  year = {2024}, volume = {14}, pages = {21298},
  note = {doi: 10.1038/s41598-024-72393-0}
}

@article{santos2026,
  author = {Santos, Ezequiel S. and Barros, Gabriel F. and Oliveira, Amanda C. N. and Silva, R{\^o}mulo M. and Freitas, Rodolfo S. M. and Valiveti, Dakshina M. and Wu, Xiao-Hui and Rochinha, Fernando A. and Coutinho, Alvaro L. G. A.},
  title = {Hybrid {DeepONet} surrogates for multiphase flow in porous media},
  journal = {Journal of Computational Physics},
  year = {2026}, volume = {561}, pages = {114981},
  note = {doi: 10.1016/j.jcp.2026.114981}
}

@article{chan2020,
  author = {Chan, S. and Elsheikh, A. H.},
  title = {Data-driven acceleration of multiscale methods for uncertainty quantification: application in transient multiphase flow in porous media},
  journal = {GEM - International Journal on Geomathematics},
  year = {2020}, volume = {11}, pages = {3},
  note = {doi: 10.1007/s13137-019-0139-1}
}

@article{silva2021,
  author = {Silva, V. L. S. and Salinas, P. and Jackson, M. D. and Pain, C. C.},
  title = {Machine learning acceleration for nonlinear solvers applied to multiphase porous media flow},
  journal = {Computer Methods in Applied Mechanics and Engineering},
  year = {2021}, volume = {384}, pages = {113989},
  note = {doi: 10.1016/j.cma.2021.113989}
}

@article{lechevallier2025,
  author = {Lechevallier, A. and Desroziers, S. and Faney, T. and Flauraud, E. and Nataf, F.},
  title = {Hybrid {Newton} method for the acceleration of well event handling in the simulation of {CO$_2$} storage using supervised learning},
  journal = {Computers \& Geosciences},
  year = {2025}, volume = {197}, pages = {105872},
  note = {doi: 10.1016/j.cageo.2025.105872}
}

@article{barsinai2019,
  author = {Bar-Sinai, Y. and Hoyer, S. and Hickey, J. and Brenner, M. P.},
  title = {Learning data-driven discretizations for partial differential equations},
  journal = {Proceedings of the National Academy of Sciences},
  year = {2019}, volume = {116}, number = {31}, pages = {15344--15349},
  note = {doi: 10.1073/pnas.1814058116}
}

@article{timofeyev2025,
  author = {Timofeyev, I. and Schwarzmann, A. and Kuzmin, D.},
  title = {Application of machine learning and convex limiting to subgrid flux modeling in the shallow-water equations},
  journal = {Mathematics and Computers in Simulation},
  year = {2025}, volume = {238}, pages = {163--178},
  note = {doi: 10.1016/j.matcom.2025.04.031}
}

@inproceedings{um2020,
  author = {Um, K. and Brand, R. and Fei, Y. and Holl, P. and Thuerey, N.},
  title = {Solver-in-the-loop: learning from differentiable physics to interact with iterative {PDE} solvers},
  booktitle = {Advances in Neural Information Processing Systems},
  volume = {33}, pages = {6111--6122}, year = {2020},
  note = {Associated preprint: arXiv:2007.00016}
}
\end{document}